\documentclass[a4paper,11pt]{article}
\pdfoutput=1
\usepackage{jcappub}
\usepackage[T1]{fontenc}
\usepackage{booktabs}
\usepackage{multirow}
\usepackage{xcolor}

\newcommand{\eV}{\,\mathrm{eV}}

\newcommand{\GeV}{\,\mathrm{GeV}}
\newcommand{\TeV}{\,\mathrm{TeV}}
\newcommand{\pc}{\,\mathrm{pc}}
\newcommand{\kpc}{\,\mathrm{kpc}}
\newcommand{\Mpc}{\,\mathrm{Mpc}}
\newcommand{\cm}{\,\mathrm{cm}}
\newcommand{\G}{\,\mathrm{G}}
\newcommand{\muG}{\,\mu\mathrm{G}}
\newcommand{\ergs}{\,\mathrm{erg\,s^{-1}}}
\newcommand{\flux}{\,\mathrm{erg\,cm^{-2}\,s^{-1}}}
\newcommand{\ergcc}{\,\mathrm{erg\,cm^{-3}}}
\newcommand{\Msun}{\,M_\odot}
\newcommand{\am}{\textsc{AM$^3$}}
\newcommand{\crp}{\textsc{CRPropa}}

\title{Line-of-sight cascade origin of very-high-energy emission from 3C~273}

\author[a]{Koichiro~Yasuda,}
\author[a]{Warren~Essey,}
\author[b,c]{Yoshiyuki~Inoue,}
\author[a,c]{Alexander~Kusenko}
\author[d,e,f]{and Soebur~Razzaque}
\affiliation[a]{Department of Physics and Astronomy, University of California,
Los Angeles, CA 90095, U.S.A.}
\affiliation[b]{College of Systems Engineering and Science, Shibaura Institute of Technology,\\ 307 Fukasaku, Minuma, Saitama 337-8570, Japan}
\affiliation[c]{Kavli Institute for the Physics and Mathematics of the Universe (WPI), UTIAS,\\ The University of Tokyo, Kashiwa, Chiba 277-8583, Japan}
\affiliation[d]{Centre for Astro-Particle Physics (CAPP) and Department of Physics, University of Johannesburg, Auckland Park 2006, South Africa}
\affiliation[e]{Department of Physics, The George Washington University, Washington, DC 20052, U.S.A.}
\affiliation[f]{National Institute for Theoretical and Computational Sciences (NITheCS), Private Bag X1, Matieland 7602, South Africa}
\emailAdd{yasuda@physics.ucla.edu}

\abstract{
VERITAS has recently reported a hard very-high-energy (VHE) component from the quasar 3C\,273, with no significant variability and far above the extrapolation of its steep GeV spectrum.
We model the core emission with the lepto-hadronic code \am, using external photon fields fixed by the interferometric sizes of the broad-line region and the hot-dust ring.
The spectrum is best described near the dust radius; just beyond it the dilute photon field allows a large population of relativistic protons, nearly all of which escape.
Propagating them with \crp, we find that their line-of-sight cascade reproduces the VERITAS spectrum with a proton power that is nearly independent of the geometry of the dust emission and below the limit set by the core spectrum, even if the protons are confined by diffusion in the emission region. Three-dimensional simulations show that the cascade is steady and point-like for a range of weak intergalactic magnetic fields compatible with current lower limits for short blazar activity times, while stronger fields require more protons.
The interpretation requires a line of sight that crosses no strongly magnetized filament or cluster of galaxies.
The scenario predicts a VHE spectrum extending beyond the horizon set for the primary photons by the extragalactic background light, and can be tested with the Cherenkov Telescope Array Observatory.
}


\begin{document}
\maketitle
\flushbottom

\section{Introduction}\label{sec:intro}

Blazars are candidate sources of ultra-high-energy cosmic rays, but whether their jets accelerate protons to such energies is not established \cite{Murase2012,Razzaque:2011jc}.
One signature is the secondary emission of protons that escape the jet and interact with the cosmic microwave background (CMB) and the extragalactic background light (EBL) along the line of sight \cite{Essey2010a,Essey2010b,Essey2011,Essey2012,Aharonian2013,Razzaque:2011jc,Murase2012,Das:2019gtu,Das:2022nyp}: the pairs produced in these interactions initiate electromagnetic cascades whose last generations reach Earth as very-high-energy (VHE) photons.
Such cascades produce a hard spectrum that extends beyond the EBL horizon of the primary photons, i.e.\ to energies at which the photons emitted by the source are absorbed, and is steady if the protons or the pairs are delayed by magnetic fields.
They have been proposed as the origin of the hard VHE spectra of distant blazars \cite{Essey2010a,Essey2011,Takami2013,EsseyKusenko2014,Kalashev2025GRB} and of the multi-TeV photons of GRB\,221009A~\cite{Kalashev2025GRB}.

The flat-spectrum radio quasar (FSRQ) 3C\,273 ($z=0.158$) \cite{Schmidt1963} allows this scenario to be tested in a source with bright external photon fields.
Its synchrotron component peaks in the far infrared and its inverse-Compton (IC) component at MeV energies, with $\nu L_\nu\sim10^{46}$--$10^{47}\ergs$ \cite{Turler1999,Soldi2008,Esposito2015}.
In the band of the \textit{Fermi} Large Area Telescope (LAT) the spectrum is soft and curved, with a 14-year average photon index $\approx2.7$ \cite{Ballet2023}, and the highest-energy photon associated with the source in the 3FHL catalogue (seven years of LAT data) has an energy of 60\,GeV \cite{Ajello2017}.
VERITAS has nevertheless reported (preliminary, International Cosmic Ray Conference 2025) a $5.2\sigma$ detection above 350\,GeV with a hard spectrum, photon index $2.45\pm0.44$, and no significant variability between high and low GeV states \cite{Benbow2025}.
These points lie one to three orders of magnitude above the log-parabola extrapolation of the simultaneous LAT spectrum \cite{Benbow2025} and require a separate component.

Two interpretations have been proposed, both of which place the VHE emission in the extended jet.
The VERITAS presentation showed a model of IC scattering of the CMB (IC/CMB) with a Doppler factor $\delta=12$ \cite{Benbow2025}, which is above the limits derived for the kiloparsec-scale knots from the \textit{Fermi} upper limits and from their proper motions, $\delta\lesssim5$--9 \cite{Meyer2014,Meyer2016}.
Ref.~\cite{Tavecchio2025} instead attributed the VHE emission to shear-accelerated electrons in the two brightest knots, which scatter the synchrotron photons of the knots in a mildly relativistic flow that does not overproduce GeV emission.

\begin{figure}[tbp]
\centering
\includegraphics[width=\textwidth]{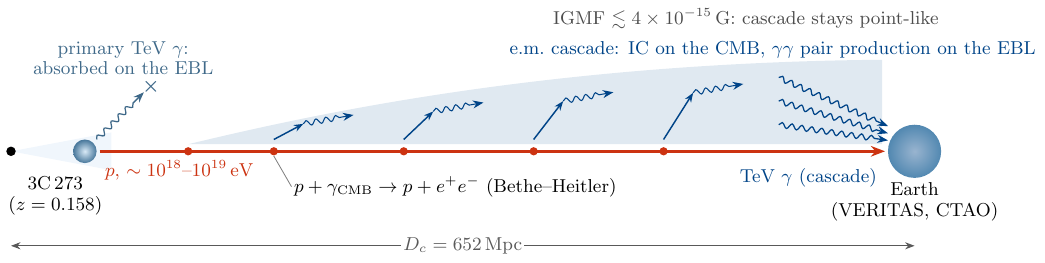}
\caption{Sketch of the scenario (not to scale). Protons escaping the jet of 3C\,273 produce Bethe--Heitler pairs on the CMB along the line of sight; the pairs initiate an electromagnetic cascade (IC scattering on the CMB, pair production on the EBL) whose last generations reach Earth as VHE photons, whereas the primary VHE photons of the source are absorbed on the EBL. IGMF: intergalactic magnetic field.}
\label{fig:scenario}
\end{figure}

The line-of-sight cascade needs no additional emission zone.
For a quasar like 3C\,273, however, the question is whether the bright external photon fields allow the required protons to escape, and whether the hadronic emission of the source itself remains compatible with the observed spectrum (figure~\ref{fig:scenario}).
Recent forecasts for the Cherenkov Telescope Array Observatory (CTAO) of such cascades from blazars, three of them FSRQs, assume that the protons are accelerated in the large-scale jet, where they escape freely \cite{Sasse2027} (see also Ref.~\cite{InoueKalashevKusenko2014}).

We address this question with the lepto-hadronic code \am\ \cite{Klinger2024} and the propagation code \crp\ \cite{AlvesBatista2022}; the external photon fields are fixed by the sizes of the broad-line region (BLR) and of the hot-dust ring measured by VLTI/GRAVITY \cite{GRAVITY2018,GRAVITY2020}.
We find that the spectrum of the core is best described with an emission region near the hot-dust radius, and that just beyond this radius the photon field is dilute enough for nearly all protons to escape.
Their line-of-sight cascade reproduces the VERITAS spectrum with a proton power of $6\times10^{42}$--$1.2\times10^{44}\ergs$, below the limit set by the spectrum of the core, provided that the proton beam is not isotropized near the source and that the line of sight crosses no strongly magnetized structure.
The cascade is point-like for intergalactic magnetic fields below $4\times10^{-15}\G$ and largely steady above $6\times10^{-16}\G$; for weaker fields it can follow changes of the proton output within a few years, if the protons cross the environment of the source undelayed. Its spectrum extends to $\sim10\TeV$, which deep observations with CTAO can test.

Section~\ref{sec:data} describes the spectral energy distribution (SED) and the nuclear photon fields. In section~\ref{sec:primary} we model the primary emission and locate the emission region, and in section~\ref{sec:protons} we determine the maximum proton content allowed by the SED and the spectrum of the escaping protons. Section~\ref{sec:propagation} describes their propagation to Earth, and section~\ref{sec:results} compares the resulting cascade with the VERITAS spectrum and gives the neutrino fluxes. Sections~\ref{sec:confinement} and~\ref{sec:environment} examine the confinement of the protons in the emission region and their deflection near the source. Section~\ref{sec:discussion} discusses the effect of the intergalactic magnetic field on the cascade, the proton power and the alternative interpretations, and section~\ref{sec:conclusions} summarizes our conclusions.
We use a flat $\Lambda$CDM cosmology with $H_0=70\,\mathrm{km\,s^{-1}\,Mpc^{-1}}$ and $\Omega_m=0.3$ ($D_c=652\Mpc$, $D_L=755\Mpc$). Primed quantities refer to the comoving frame of the emission region.

\section{Observational input}\label{sec:data}

\begin{figure}[tbp]
\centering
\includegraphics[width=\textwidth]{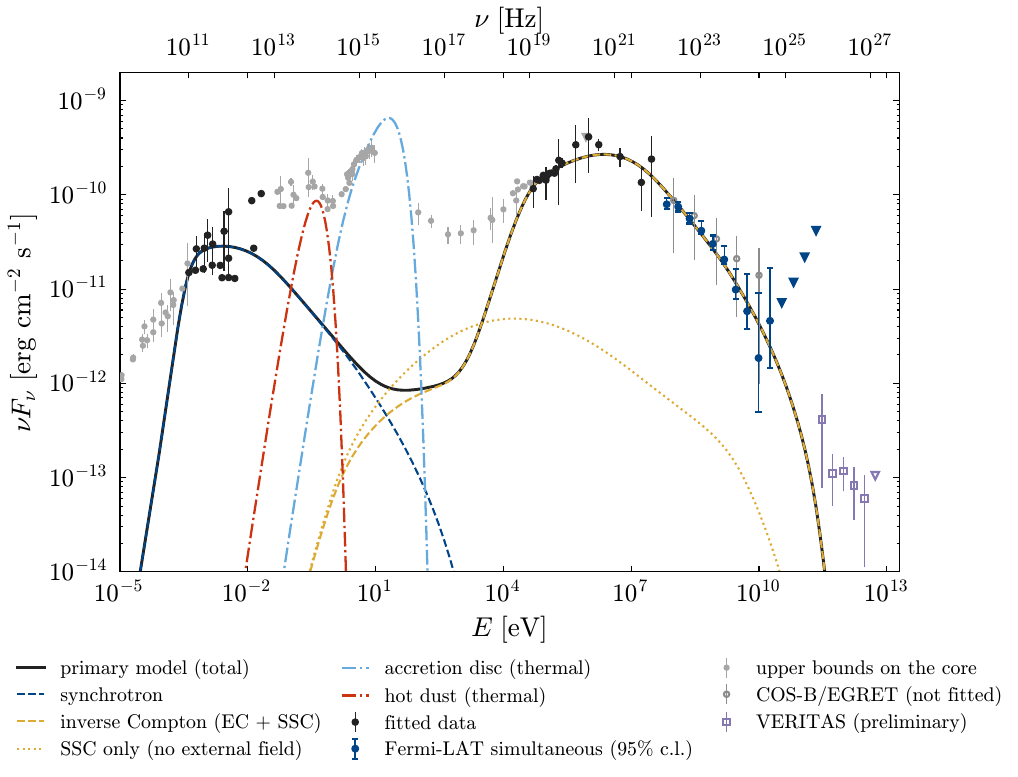}
\caption{Long-term-average SED of 3C\,273 and the fiducial primary model (black), including EBL absorption, with its synchrotron and IC components (external Compton, EC, plus synchrotron self-Compton, SSC); the dotted line is the IC emission of the same model without external photon fields (SSC only). 
Dash-dotted lines show the thermal emission of the accretion disc (Shakura--Sunyaev disc with the parameters of table~\ref{tab:source}, seen face-on) and of the hot dust (blackbody), which are not part of the jet model. Black points and the blue \textit{Fermi}-LAT points (simultaneous with the VERITAS observations, 95\% c.l. errors as presented) are fitted; grey points are upper bounds on the core emission (triangles: upper limits); open circles are the COS-B/EGRET averages; purple squares are the preliminary VERITAS points \cite{Benbow2025}.}
\label{fig:sed}
\end{figure}

We compiled a long-term-average SED of 3C\,273 from radio to TeV energies (141 data points).
Radio to ultraviolet and the MeV data of the \textit{Compton Gamma Ray Observatory} era are the long-term means of the 3C\,273 database of the INTEGRAL Science Data Centre (ISDC) \cite{Turler1999,Soldi2008}, complemented by \textit{Planck} \cite{Planck2016PCCS2}; hard X-rays are from the \textit{Swift}/BAT \cite{Lien2025} and INTEGRAL/IBIS \cite{Krivonos2022} surveys, and MeV data from COMPTEL \cite{Schonfelder2000}. The COS-B/EGRET averages of the ISDC database \cite{Soldi2008} are shown in figure~\ref{fig:sed} for comparison but are not fitted. In the GeV band we use the \textit{Fermi}-LAT spectrum simultaneous with the VERITAS observations (68\,MeV--18\,GeV and upper limits at 34--220\,GeV) shown with the VERITAS detection \cite{Benbow2025}; its errors are 95\% confidence intervals, which we convert to $1\sigma$ by dividing the logarithmic errors by 1.96.
The data in the other bands are not simultaneous \cite{Soldi2008,Collmar2000b}; our aim is the time-averaged emission.
We fit the bands dominated by the parsec-scale jet, the sub-millimetre to far infrared ($10^{11}$--$10^{13}$\,Hz) \cite{Dicken2008} and 50\,keV--100\,GeV \cite{Madsen2015}, after converting the uncertainty of each point into the mean of its upper and lower logarithmic errors, averaging the data in bins of 0.2\,dex and adding a systematic error of 0.1\,dex for variability. The radio band, the mid-infrared to X-ray band (dominated by the dust, the disc and the corona; figure~\ref{fig:sed}) and the VHE points are upper bounds on the core model, which is penalized only where it exceeds such a point (for the VERITAS points, the upper end of the error bar) or an upper limit.

The LAT and VERITAS spectra were digitized from the conference presentation \cite{Benbow2025}; the VERITAS spectrum has five flux points between 0.3 and 3\,TeV and an upper limit at 5.4\,TeV, with statistical and systematic errors. The significance of the detection is $4.9\sigma$ after trials, the flux above 350\,GeV is $\approx0.2\%$ of that of the Crab Nebula, and the photon index of $2.45\pm0.44$ was fitted between 0.225 and 4\,TeV. These results are preliminary.
EBL absorption is computed with the model of Ref.~\cite{Dominguez2011} (see also Ref.~\cite{Inoue2013}) ($\tau=0.38$ and 1.76 at 0.3 and 1\,TeV).

The nuclear photon fields are listed in table~\ref{tab:source}.
The BLR radius is the GRAVITY Pa$\alpha$ radius \cite{GRAVITY2018}, consistent with H$\beta$ reverberation \cite{Zhang2019}; the BLR luminosity is distributed between H\,Ly$\alpha$ and He\,\textsc{ii}\,Ly$\alpha$ (2:1), plus 1\% of the disc emission scattered by the BLR \cite{Klinger2024,Rodrigues2024}.
The hot-dust radius is the GRAVITY $K$-band radius \cite{GRAVITY2020}, with the temperature and luminosity of Ref.~\cite{Landt2011}.
These radii are factors $\approx2$ (BLR) and $\approx10$ (dust) smaller than those of the scaling relations used in most SED models of 3C\,273 \cite{Ghisellini2009}.

\begin{table}[tbp]
\centering
\small
\begin{tabular}{@{}llll@{}}
\toprule
Quantity & Symbol & Value & Reference \\
\midrule
Black-hole mass & $M_\mathrm{BH}$ & $3\times10^{8}\Msun$ & \cite{Thorne2025} \\
Accretion-disc luminosity & $L_\mathrm{disk}$ & $4.5\times10^{46}\ergs$ & \cite{Thorne2025} \\
BLR radius, luminosity & $R_\mathrm{BLR}$, $L_\mathrm{BLR}$ & $0.12\pc$, $0.1L_\mathrm{disk}$ & \cite{GRAVITY2018,Ghisellini2009} \\
Hot-dust radius & $R_\mathrm{dust}$ & $0.567\pm0.106\pc$ & \cite{GRAVITY2020} \\
Hot-dust temperature, luminosity & $T_\mathrm{dust}$, $L_\mathrm{dust}$ & 1400\,K, $8\,(6$--$12)\times10^{45}\ergs$ & \cite{Landt2011} \\
Bulk Lorentz and Doppler factors & $\Gamma$, $\delta$ & 15, 15 & \cite{Lister2019} \\
\bottomrule
\end{tabular}
\caption{Fixed source parameters; the upper ends of the uncertainty of $R_\mathrm{dust}$ and of the range of $L_\mathrm{dust}$ are used in section~\ref{sec:discussion}. $\delta=\Gamma$ matches the maximum apparent speed $14.9c$ of the parsec-scale jet \cite{Lister2019}.}
\label{tab:source}
\end{table}

\section{Primary emission}\label{sec:primary}

\subsection{Model}

\begin{figure}[tbp]
\centering
\includegraphics[width=\textwidth]{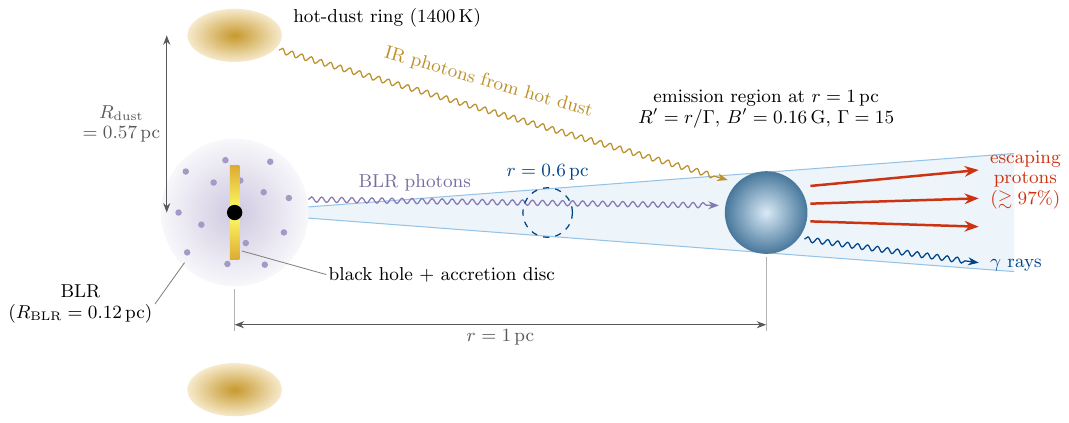}
\caption{Geometry of the nucleus (not to scale). The emission region of radius $R'=r/\Gamma$ moves along the jet at a distance $r$ from the black hole, and the BLR and the hot-dust ring provide the external photons. Beyond the dust ring, at the fiducial $r=1\pc$, the target photon field is dilute and most protons escape; the dashed circle marks the $r=0.6\pc$ solution for the emission region.}
\label{fig:geometry}
\end{figure}

The emission region is a spherical blob of comoving radius $R'=r/\Gamma$ at a distance $r$ from the black hole (figure~\ref{fig:geometry}), with a tangled magnetic field $B'$, into which electrons (and, in section~\ref{sec:protons}, protons) are injected.
\am\ \cite{Klinger2024} solves the coupled kinetic equations of electrons, positrons, protons, neutrons, pions, muons, neutrinos and photons, including synchrotron emission and self-absorption, IC scattering including the Klein--Nishina regime, photon--photon pair production, Bethe--Heitler pair production \cite{KelnerAharonian2008} and photo-meson production \cite{Hummer2010}.
Particles escape on the time scale $t'_\mathrm{esc}=R'/c$; diffusive confinement of the protons is considered in section~\ref{sec:confinement}.
Electrons are injected with a broken power law, $dN/d\gamma\propto\gamma^{-p_1}$ for $\gamma_\mathrm{min}\leq\gamma<\gamma_\mathrm{br}$ and $\propto\gamma^{-p_2}$ above $\gamma_\mathrm{br}$, with an exponential cutoff at $\gamma_\mathrm{max}$.

The external photon fields are injected as isotropic populations with comoving energy density \cite{Ghisellini2009}
\begin{equation}
u'_i(r)=\frac{\Gamma^2L_i}{4\pi R_i^2c}\,f_i(r),
\label{eq:uext}
\end{equation}
with $f_i=17/12$ for $r\leq R_i$ and the tangential-emission approximation of Ref.~\cite{Ghisellini2009} for $r\geq3R_i$, which is not valid closer to $R_i$; for $R_i<r<3R_i$ we interpolate $\log f_i$ linearly in $\log r$  between $17/12$ and $f_i(3R_i)=3.2\times10^{-5}$ (for $\Gamma=15$), i.e.\ $f_i\propto(r/R_i)^{-9.7}$; the tangential approximation becomes negative for $r\lesssim2R_i$. Compared with an optically thin, isotropically emitting spherical shell, this prescription is within 10\% at $1.76R_i$, the fiducial location relative to the dust, but twice higher at $1.06R_i$ and 3--7 times lower at 2.5--7$R_i$, which affects the scan points at 2 and 4\,pc.
The photon energies are boosted by $\Gamma$ inside $R_i$ and by $\Gamma(1-\beta\cos\xi)$, with $\beta=(1-\Gamma^{-2})^{1/2}$ and $\xi=\arcsin(R_i/r)$, outside. The solutions discussed below, at $r=1\pc$ ($1.76R_\mathrm{dust}$) and $r=0.6\pc$ ($1.06R_\mathrm{dust}$), lie in the interpolated range. We therefore also consider a thin dust ring of radius $R_\mathrm{dust}$ in the disc plane, the model used to derive $R_\mathrm{dust}$ from the GRAVITY interferometry \cite{GRAVITY2020}, for which all dust photons arrive at an angle $\psi$ with $\cos\psi=r/(r^2+R_\mathrm{dust}^2)^{1/2}$ and
\begin{equation}
u'_\mathrm{dust}=\frac{\Gamma^2(1-\beta\cos\psi)^2L_\mathrm{dust}}{4\pi c\,(r^2+R_\mathrm{dust}^2)}
\label{eq:ring}
\end{equation}
(section~\ref{sec:discussion}).
Escaping photons are attenuated by the external fields when $r<R_i$ and by the EBL.
The observed spectrum is
\begin{equation}
\nu F_\nu(E)=\frac{\delta^4}{4\pi D_L^2}\,E'^2\,n'(E')\,\frac{V'}{t'_\mathrm{esc}},\qquad E=\frac{\delta E'}{1+z},
\label{eq:flux}
\end{equation}
where $n'(E')$ is the steady-state photon density per unit energy and $V'=\frac{4}{3}\pi R'^3$.
For the parameters of the \am\ model of 3C\,273 of Ref.~\cite{Rodrigues2024}, our implementation reproduces their synchrotron component within 8\% and their IC component between X-rays and 10\,MeV within 17\%.

\subsection{Location of the emission region}

\begin{figure}[tbp]
\centering
\includegraphics[width=\textwidth]{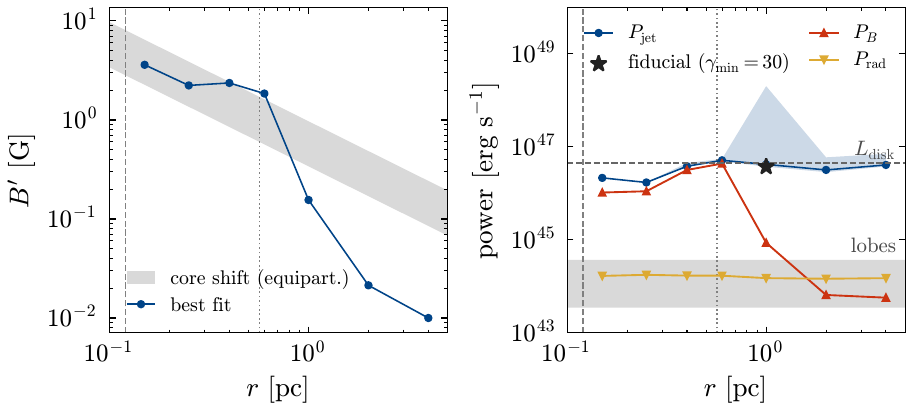}
\caption{Leptonic solutions as a function of the distance $r$ of the emission region. Left: magnetic field compared with the core-shift estimate $B'=0.34$--$0.97\G\,(r/1\pc)^{-1}$ \cite{Lisakov2017}. Right: one-sided jet powers $P_\mathrm{jet}=P_B+P_e+P_{p,\mathrm{cold}}$ (one cold proton per electron), $P_B$ and $P_\mathrm{rad}$; at each $r$, $\gamma_\mathrm{min}$ is free between 1 and 100, and the band covers the refits with $\gamma_\mathrm{min}=1$, 3, 10, 30 and 100 that describe the data as well as the best fit; the star marks the fiducial solution. Vertical lines mark $R_\mathrm{BLR}$ (dashed) and $R_\mathrm{dust}$ (dotted), and the horizontal dashed line the disc luminosity $L_\mathrm{disk}$; the grey band is the time-averaged jet power inferred from the lobes, $(0.35$--$3.7)\times10^{44}\ergs$ \cite{Punsly2016,Harwood2022}. 
}
\label{fig:rscan}
\end{figure}

We fitted the electron parameters for $r=0.15$--$4\pc$ (figure~\ref{fig:rscan}), with $1\leq p_1\leq2.9$ and $B'\geq0.01\G$. The fits at 0.15, 0.4, 0.6, 2 and 4\,pc are limited by these ranges ($p_1=1$, and $B'=0.01\G$ at 4\,pc), whereas the 1\,pc solution lies inside them.
Inside the BLR ($r\leq0.1\pc$, not included in figure~\ref{fig:rscan}) photons above 10\,GeV are absorbed on their way out ($\tau\simeq13$ at 10\,GeV for $r=0.03\pc$), whereas the LAT detects photons up to 60\,GeV \cite{Ajello2017} and no BLR absorption features \cite{Costamante2018} are visible; therefore these locations are excluded.
The best descriptions are obtained near the hot-dust radius, $r\simeq0.6$--$1\pc$, consistent with the $\gamma$-ray--radio delays \cite{Chidiac2016,Lisakov2017} and with Ref.~\cite{Kang2014}.
At the dust radius ($r=0.6\pc$) the interpolated field gives $u'_\mathrm{dust}\simeq1.3\ergcc$ and a solution with $B'\simeq1.8\G$, resulting in a magnetically dominated jet (for a thin dust ring the dust photon field is 23 times weaker and $B'=0.39\G$; section~\ref{sec:discussion}); at $r=1\pc$ the comoving dust field is two orders of magnitude weaker and the solution has $B'=0.16\G$, resulting in a particle-dominated jet.
Both describe the SED nearly equally well. We adopt $r=1\pc$, whose dilute target field allows a large proton content (section~\ref{sec:protons}); the $r=0.6\pc$ case is discussed in section~\ref{sec:discussion}.

\subsection{Fiducial solution at \texorpdfstring{$r=1\pc$}{r = 1 pc}}\label{sec:fiducial}

The data constrain $\gamma_\mathrm{min}$ only weakly. Since the number of cold protons scales with the number of low-energy electrons, $\gamma_\mathrm{min}=1$ would imply a jet power of $2\times10^{48}\ergs$, about fifty times the Eddington luminosity. We adopt $\gamma_\mathrm{min}=30$, the largest value allowed by the data.
The parameters are listed in table~\ref{tab:fiducial} and the SED is shown in figure~\ref{fig:sed}; the high-energy hump is IC scattering of the hot-dust photons, with a smaller synchrotron self-Compton (SSC) contribution in X-rays. The dotted curve in figure~\ref{fig:sed} is the IC emission of the same model, with the same parameters, without the external photon fields, i.e.\ pure SSC. The SSC contribution is included in the total, but it is lower than this curve, because with the external fields the external-Compton (EC) cooling reduces the number of high-energy electrons.

The jet power, $P_\mathrm{jet}\approx3.7\times10^{46}\ergs$ per side, is comparable to the disc luminosity and to the Eddington luminosity ($3.8\times10^{46}\ergs$; for the adopted black-hole mass the disc luminosity is 1.2 times the Eddington luminosity). The jet is particle dominated ($P_B/P_e\approx0.65$), and $B'$ is a factor 2--6 below the core-shift estimate \cite{Lisakov2017}. The radiated power, $1.5\times10^{44}\ergs$ ($P_\mathrm{rad}=L'\Gamma^2/4\approx L_\mathrm{obs}/4\Gamma^2$ for $\delta=\Gamma$, with $L'$ the comoving and $L_\mathrm{obs}$ the observed isotropic-equivalent luminosity), is set by the observed luminosity and hardly depends on $\gamma_\mathrm{min}$ ($1.65\times10^{44}\ergs$ for $\gamma_\mathrm{min}=1$). 
As in other SED-based estimates \cite{Ghisellini2010,Paliya2017}, the core jet power exceeds the time-averaged power inferred from the radio lobes \cite{Punsly2016,Harwood2022} by two to three orders of magnitude. Earlier one-zone estimates of the radiated power, $(1.1$--$3.4)\times10^{45}\ergs$ \cite{Celotti2008,Ghisellini2010,Paliya2017}, use $P_\mathrm{rad}=L'\Gamma^2$ \cite{Celotti2008} or $8\Gamma^2L_\mathrm{obs}/3\delta^4$ for both jets \cite{Paliya2017} and model states three to six times more luminous than the long-term-average SED used here; in our convention they correspond to $(3$--$9)\times10^{44}\ergs$. Their jet powers, $(3.2$--$3.6)\times10^{47}\ergs$, are higher mainly because the number of cold protons grows as $\gamma_\mathrm{min}$ decreases ($\gamma_\mathrm{min}=1$ in Refs.~\cite{Celotti2008,Ghisellini2010}).

\begin{table}[tbp]
\centering
\small
\begin{tabular}{@{}lll@{}}
\toprule
Parameter & Symbol & Value \\
\midrule
Blob radius & $R'=r/\Gamma$ & $2.06\times10^{17}\cm$ \\
Magnetic field & $B'$ & $0.156\G$ \\
Electron injection power (comoving) & $L'_e$ & $1.05\times10^{43}\ergs$ \\
Electron Lorentz factors & $\gamma_\mathrm{min}$, $\gamma_\mathrm{br}$, $\gamma_\mathrm{max}$ & 30 (fixed), 810, $5.1\times10^{4}$ \\
Electron indices & $p_1$, $p_2$ & 2.38, 3.11 \\
Comoving energy densities [$\ergcc$] & $u'_\mathrm{dust}$, $u'_\mathrm{BLR}$, $u'_B$ & $8.8\times10^{-3}$, $5.6\times10^{-6}$, $9.6\times10^{-4}$ \\
\midrule
Jet powers [$\ergs$] & $P_B$, $P_e$, $P_{p,\mathrm{cold}}$ & $8.6\times10^{44}$, $1.3\times10^{45}$, $3.5\times10^{46}$ \\
Total jet power & $P_\mathrm{jet}$ & $3.7\times10^{46}\ergs$ \\
Radiated power & $P_\mathrm{rad}$ & $1.5\times10^{44}\ergs$ \\
Variability time scale & $R'(1+z)/(c\delta)$ & 6.1\,d \\
Hillas energy & $eB'R'$ & $9.6\times10^{18}\eV$ \\
\bottomrule
\end{tabular}
\caption{Fiducial primary model ($r=1\pc$, $\Gamma=\delta=15$). Powers are one-sided, $P_i=\pi R'^2\Gamma^2\beta c\,u'_i$ \cite{Celotti2008}; $P_{p,\mathrm{cold}}$ assumes one cold proton per electron; $P_\mathrm{rad}=L'\Gamma^2/4$ \cite{Ghisellini2010}.}
\label{tab:fiducial}
\end{table}

\section{Relativistic protons in the emission region}\label{sec:protons}

We add protons with $dN/dE\propto E^{-2}$ above $E'_\mathrm{min}=1.2\GeV$ and an exponential cutoff at $E'_\mathrm{max}=10^{17}$, $10^{18}$ and $9.6\times10^{18}\eV$ (the Hillas limit), keeping the electrons fixed, and increase the proton power, $P_p=\pi R'^2\Gamma^2\beta c\,u'_p$ as in table~\ref{tab:fiducial}, until the core SED is no longer described.
The limit comes from the emission of the secondary pairs and photons in the source, which exceeds the upper end of the error bar of the VERITAS point at 0.5\,TeV (an upper bound on the core emission); the LAT upper limits above 30\,GeV and the IceCube limit \cite{Aartsen2020} are less constraining (for the latter we fold the muon-neutrino flux with the effective area of Ref.~\cite{Aartsen2020} and compare the expected number of events with that of the $E^{-2}$ upper limit).
The maximum proton powers are $P_p<2.7\times10^{45}$, $4.2\times10^{44}$ and $2.4\times10^{44}\ergs$ (table~\ref{tab:results}), 2.5--7 times above those at $r=0.6\pc$, where the interpolated comoving dust field is 140 times denser (section~\ref{sec:discussion}).

\begin{figure}[tbp]
\centering
\includegraphics[width=\textwidth]{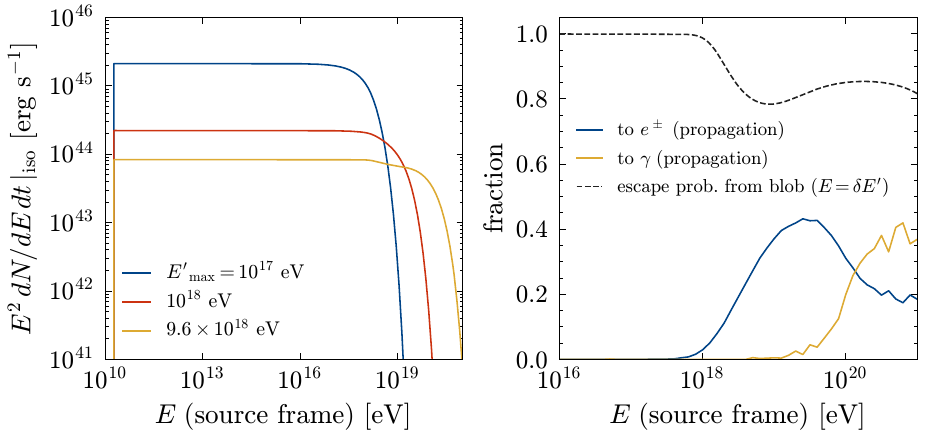}
\caption{Left: isotropic-equivalent spectra of the escaping protons for the proton contents that reproduce the VERITAS data (section~\ref{sec:results}). Right: fraction of the proton energy transferred to pairs and photons between 3C\,273 and Earth (\crp), and the escape probability $f_\mathrm{esc}$ (dashed, plotted at $E=\delta E'$).}
\label{fig:protons}
\end{figure}

The probability that a proton escapes the emission region before it undergoes a photo-meson interaction ($p\gamma$) or loses its energy to Bethe--Heitler pair production (BH), synchrotron emission (syn) or IC scattering,
\begin{equation}
f_\mathrm{esc}(E')=\frac{t'^{-1}_\mathrm{esc}}{t'^{-1}_\mathrm{esc}+t'^{-1}_{p\gamma}+t'^{-1}_\mathrm{BH}+t'^{-1}_\mathrm{syn}+t'^{-1}_\mathrm{IC}} ,
\end{equation}
exceeds 0.78 at all comoving energies up to $10^{20}\eV$ (figure~\ref{fig:protons}, right). A photo-meson interaction removes only 18--45\% of the proton energy, so that $f_\mathrm{esc}$ is a lower limit to the fraction of the energy that escapes: 97.7--99.6\% of the injected proton energy escapes ($\approx88$--99\% for a confinement time ten times longer without advection; diffusive confinement with advection is treated in section~\ref{sec:confinement}).
The escaping protons are beamed like the photons; their isotropic-equivalent emission rate towards the observer is
\begin{equation}
Q(E)\equiv E\frac{dN}{dE\,dt}\bigg|_\mathrm{iso}=\delta^3\,\frac{n'_p(E')\,V'}{t'_\mathrm{esc}},\qquad E=\delta E',
\label{eq:Q}
\end{equation}
where $n'_p(E')=E'\,dN'/(dE'\,dV')$ is the steady-state proton density per unit $\ln E'$; the transformation is the same as for the photons (eq.~\eqref{eq:flux}), whose density $n'$ is per unit energy. $Q(E)$ is the number of protons emitted per unit $\ln E$ per unit time (in s$^{-1}$), so that $E\,Q(E)$ is the power per unit $\ln E$.
The escaping spectra are shown in figure~\ref{fig:protons} (left). The conditions under which this beaming survives the passage through the environment of the source are discussed in section~\ref{sec:environment}.

\section{Intergalactic propagation}\label{sec:propagation}

We propagate the escaping protons over $D_c=652\Mpc$ with \crp\ \cite{AlvesBatista2022} in one dimension, i.e.\ neglecting deflections in the intergalactic magnetic field (IGMF), including photo-meson production (SOPHIA \cite{Mucke2000}) and Bethe--Heitler pair production on the CMB and the EBL \cite{Dominguez2011}, adiabatic losses and neutron decay. The secondary electrons and photons cascade through pair production on the CMB, the EBL and the radio background \cite{ProtheroeBiermann1996} and IC scattering.
Protons above $\sim10^{18}\eV$ lose a significant fraction of their energy, mainly to Bethe--Heitler pairs of $10^{14}$--$10^{17}\eV$: a $10^{19}\eV$ proton transfers 37\% of its energy to pairs (figure~\ref{fig:protons}, right).

\begin{figure}[tbp]
\centering
\includegraphics[width=\textwidth]{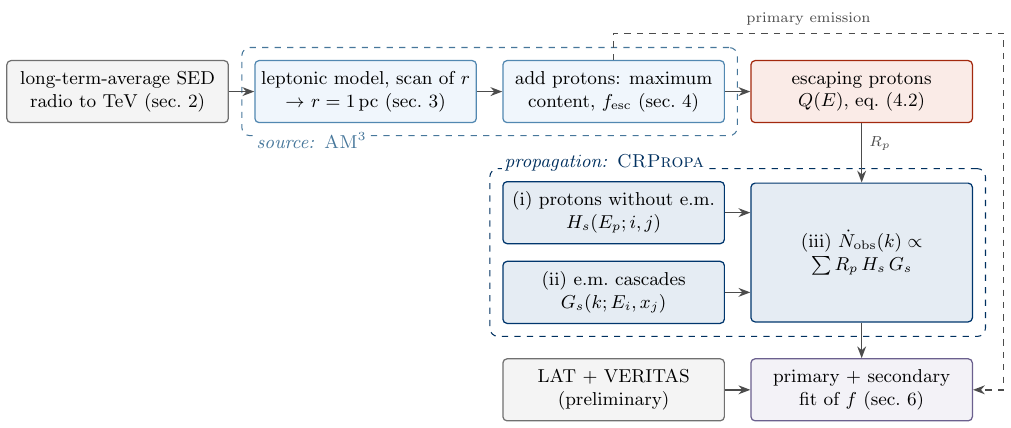}
\caption{Calculation chain. The primary emission and the escaping protons are computed with \am\ (sections~\ref{sec:primary} and \ref{sec:protons}), their propagation with \crp\ in the three steps described in the text, and the proton content is fitted to the LAT and VERITAS data together with the primary emission (section~\ref{sec:results}).}
\label{fig:method}
\end{figure}

\begin{figure}[tbp]
\centering
\includegraphics[width=\textwidth]{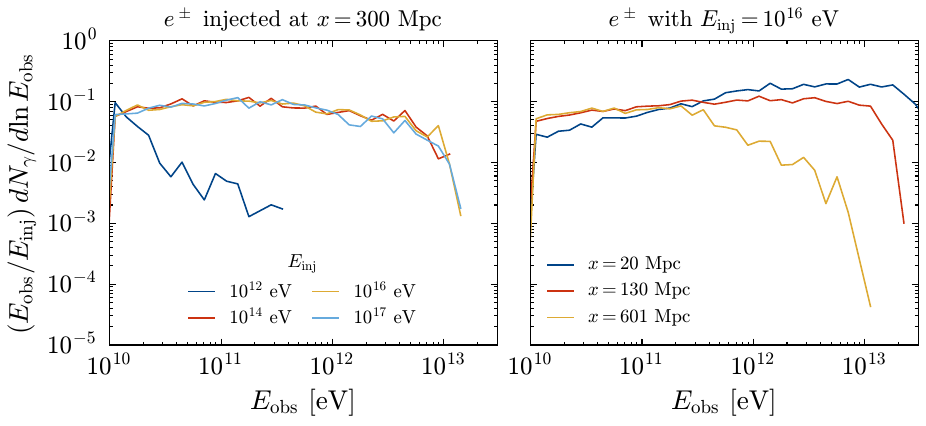}
\caption{Cascade Green's functions: arriving photon spectrum per unit injected energy for electrons injected with different energies at $x=300\Mpc$ from Earth (left) and with $E_\mathrm{inj}=10^{16}\eV$ at different distances $x$ (right).}
\label{fig:green}
\end{figure}

A direct simulation is prohibitively expensive, since each $10^{19}\eV$ proton produces $\sim3\times10^{3}$ electrons and positrons. Because the cascade is linear in the particle densities, we split it into three steps (figure~\ref{fig:method}).
(i) Protons with $E_p=10^{16}$--$10^{21}\eV$ (0.1\,dex grid) are propagated without following the electromagnetic cascade, and the energy injected into secondaries of species $s\in\{e,\gamma\}$ is recorded on a grid of injection energies $i$ and distances $j$ from Earth ($E_i$, $x_j$),
\begin{equation}
H_s(E_p;i,j)=\frac{1}{N_p}\sum_{a:\,s_a=s,\ E_a\in i,\ x_a\in j}w_a\,E_a ,
\end{equation}
where $N_p=60$ is the number of simulated protons per energy and $w_a$ the statistical weight of secondary $a$ (unity in this step).
(ii) For each species, injection energy $E_i=10^{10}$--$10^{17}\eV$ and distance $x_j$, we simulate the electromagnetic cascade down to 10\,GeV and define the Green's function as the number of photons arriving in the energy bin $k$ per unit injected energy,
\begin{equation}
G_s(k;E_i,x_j)=\frac{1}{N E_i}\sum_{l\in k}w_l ,
\end{equation}
where $N=100$--1200 is the number of injected particles (fewer at higher $E_i$) and $w_l$ the weight of photon $l$ from the thinning of the cascade (\crp\ thinning parameter 0.9).
Electrons injected above $\sim10^{14}\eV$ produce the same arriving spectrum per unit injected energy (figure~\ref{fig:green}), so above $10^{17}\eV$ we use $G_s(k;10^{17}\eV,x_j)$; at $x=300\Mpc$ the arriving energy fractions for $10^{17}$ and $10^{18}\eV$ injection agree within 10\%, and four times more simulated particles change the cascade spectra by less than 5\%.
(iii) With the proton emission rates $R_p=Q(E_p)\,\Delta\ln E_p$, the photon arrival rate is
\begin{equation}
\dot N_\mathrm{obs}(k)=\frac{1}{1+z}\sum_pR_p\sum_{s,i,j}H_s(E_p;i,j)\,G_s(k;E_i,x_j),
\end{equation}
and the observed flux is $E^2dN/dE=E_k\dot N_\mathrm{obs}(k)/(4\pi D_c^2\,\Delta\ln E)$. Cosmogenic neutrinos are obtained from step (i). The angular and temporal spread of the cascade in the IGMF is obtained from a three-dimensional version of step (ii) (section~\ref{sec:discussion}).

\section{Results}\label{sec:results}

\begin{figure}[tbp]
\centering
\includegraphics[width=\textwidth]{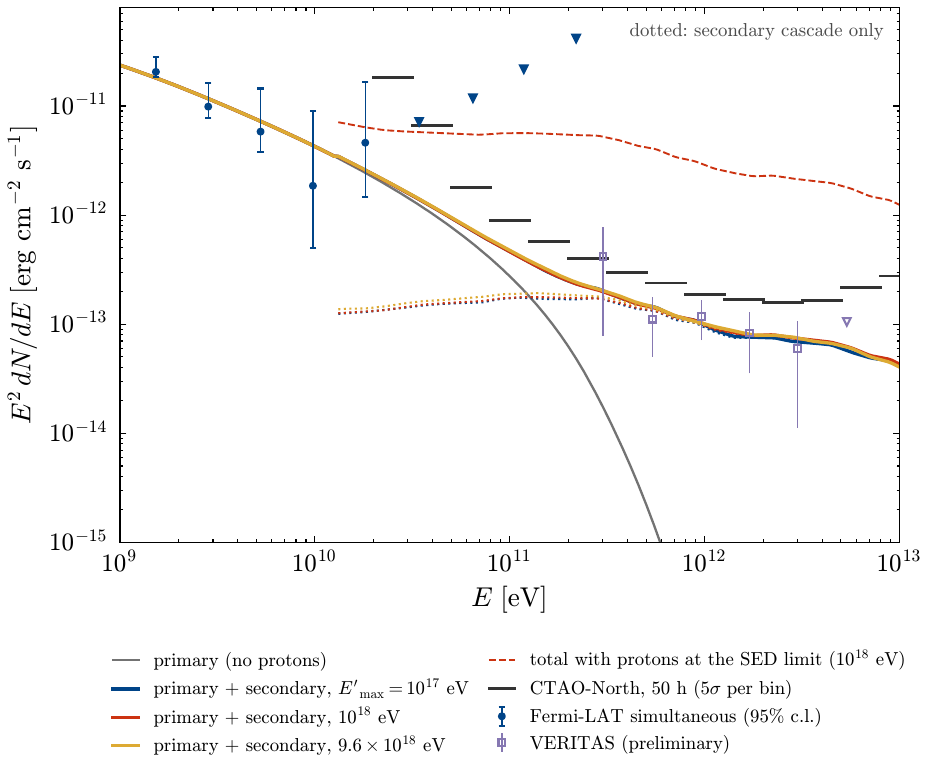}
\caption{GeV--TeV spectrum of 3C\,273. Grey: primary emission without protons. Coloured solid lines: primary plus secondary emission for three values of $E'_\mathrm{max}$; dotted: the cascade alone. Dashed: total emission with the proton content at the SED limit ($E'_\mathrm{max}=10^{18}\eV$). Blue points: \textit{Fermi}-LAT spectrum simultaneous with the VERITAS observations (95\% c.l. errors and upper limits); purple squares: preliminary VERITAS points \cite{Benbow2025}. Horizontal bars: 50-h differential sensitivity of CTAO-North (5$\sigma$ per 0.2-dex bin; prod5 v0.1, Alpha configuration \cite{CTAOprod5IRF2021}, digitized from the published sensitivity curve).}
\label{fig:main}
\end{figure}

With the maximum proton content, the line-of-sight cascade peaks at 110--140\,GeV with $E^2dN/dE\approx(4$--$8)\times10^{-12}\flux$ (table~\ref{tab:results}) and exceeds the VERITAS flux at 1\,TeV by a factor of 18--34, although the cascade alone stays below the LAT upper limits.
We therefore scale the proton content by a factor $f$ and fit $f$ to the core SED and the VERITAS points simultaneously. The secondary emission is $f F_\mathrm{sec}$ and the primary emission is $F_\mathrm{lep}+f\,(F_\mathrm{lim}-F_\mathrm{lep})$, where $F_\mathrm{lep}$, $F_\mathrm{lim}$ and $F_\mathrm{sec}$ are the primary model without protons, the primary model at the limit and the cascade at the limit; because the target photons of the protons are dominated by the external fields, this holds for all $f$ used here (to 0.1\% at $f=0.76$, the largest value, section~\ref{sec:discussion}).
For all three $E'_\mathrm{max}$, a proton content of 2.5--5\% of the limit, $P_p=6\times10^{42}$--$1.2\times10^{44}\ergs$, reproduces the VERITAS spectrum without degrading the description of the LAT data (figure~\ref{fig:main}).
The primary component dominates below $\approx130\GeV$ and the cascade above; the cascade slope between 0.3 and 3\,TeV, $E^2dN/dE\propto E^{\approx-0.4}$, matches the VERITAS index.

\begin{figure}[tbp]
\centering
\includegraphics[width=\textwidth]{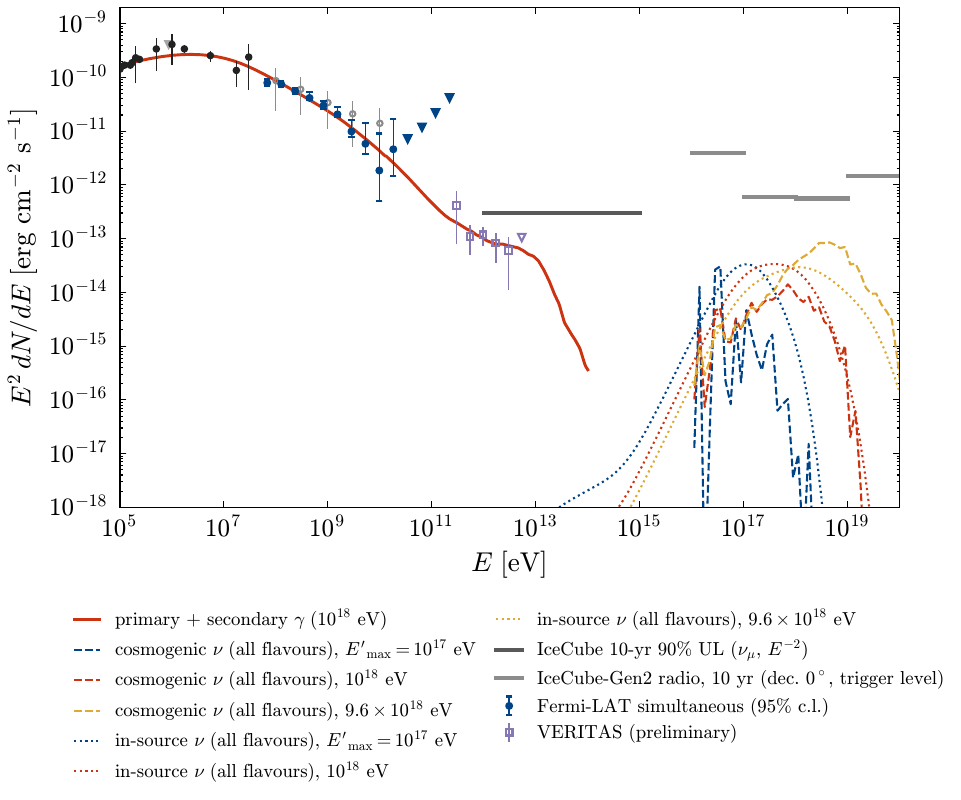}
\caption{Broadband photon spectrum (primary plus secondary, $E'_\mathrm{max}=10^{18}\eV$) and cosmogenic (dashed) and in-source (dotted) neutrino fluxes, compared with the IceCube 10-year upper limit for 3C\,273 \cite{Aartsen2020} (for $\nu_\mu+\bar\nu_\mu$ with an $E^{-2}$ spectrum, whereas the neutrino curves are for all flavours) and with the ten-year sensitivity of the IceCube-Gen2 radio array to a steady source at declination $0^\circ$, obtained by dividing its 90\% c.l. fluence sensitivity per energy decade \cite{Hallmann2021} by ten years. The data points are as in figure~\ref{fig:sed}. Fluctuations of the neutrino curves reflect the Monte Carlo statistics. 
}
\label{fig:broadband}
\end{figure}

Photo-meson production on the CMB and the EBL yields all-flavour cosmogenic neutrino fluxes~\cite{Essey2010b,Essey2011,KalashevKusenkoEssey2013,Kochocki2021} of at most $\sim9\times10^{-14}\flux$ at $10^{16}$--$10^{19}\eV$ (figure~\ref{fig:broadband}), and neutrinos produced in the emission region reach $\approx3\times10^{-14}\flux$, both far below the IceCube sensitivity: folded with the effective area of the ten-year point-source search, they give less than $10^{-3}$ of the events of its upper limit \cite{Aartsen2020}. Their sum is also a factor of 5--16 below the ten-year sensitivity of the planned IceCube-Gen2 radio array for a steady source, estimated from its 90\% c.l. fluence sensitivity per energy decade at trigger level for a source at the horizon, declination $0^\circ$ \cite{Hallmann2021} (3C\,273 is at declination $+2^\circ$); the closest approach is at $\sim3\times10^{18}\eV$ for the Hillas limit, where the cosmogenic flux dominates. With Bohm diffusion in the emission region (section~\ref{sec:confinement}) their sum comes within a factor of 1.7--2.4 of this sensitivity.

\begin{table}[tbp]
\centering
\small
\begin{tabular}{@{}lccc@{}}
\toprule
 & $E'_\mathrm{max}=10^{17}\eV$ & $10^{18}\eV$ & $9.6\times10^{18}\eV$ \\
\midrule
SED limit on the proton power $P_p$ [$\ergs$] & $2.7\times10^{45}$ & $4.2\times10^{44}$ & $2.4\times10^{44}$ \\
Escaping fraction of the proton energy & 99.6\% & 98.7\% & 97.7\% \\
Cascade peak at the limit [$\flux$] & $3.8\times10^{-12}$ & $5.1\times10^{-12}$ & $7.7\times10^{-12}$ \\
\midrule
Fraction of the limit reproducing VERITAS, $f$ & 0.046 & 0.035 & 0.025 \\
Proton power $P_p$ [$\ergs$] & $1.2\times10^{44}$ & $1.5\times10^{43}$ & $6.1\times10^{42}$ \\
Isotropic-equivalent proton luminosity [$\ergs$] & $3.8\times10^{46}$ & $4.4\times10^{45}$ & $1.8\times10^{45}$ \\
\bottomrule
\end{tabular}
\caption{Proton content of the fiducial emission region.}
\label{tab:results}
\end{table}

\section{Confinement of the protons in the emission region}\label{sec:confinement}

\begin{figure}[tbp]
\centering
\includegraphics[width=\textwidth]{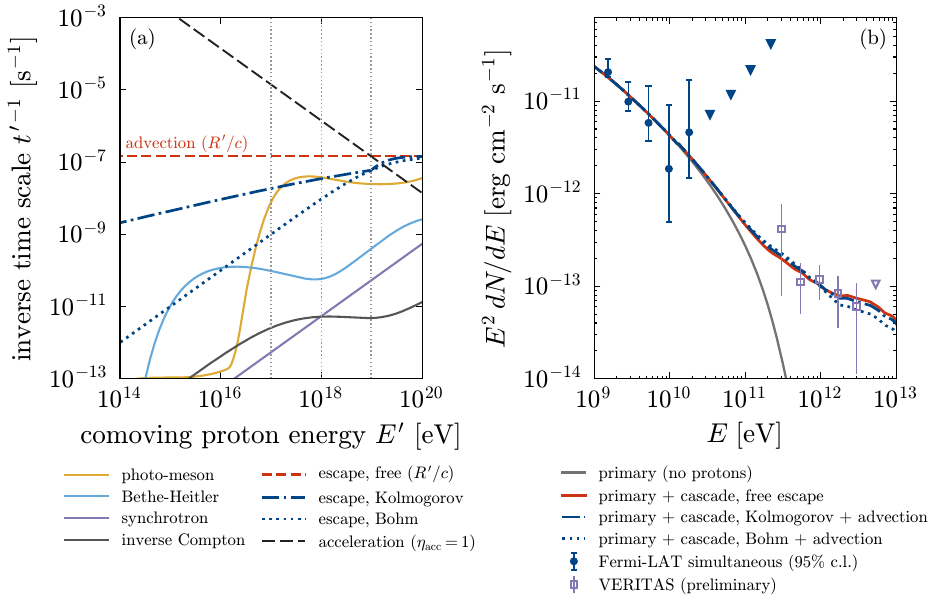}
\caption{Confinement of the protons in the fiducial emission region at $r=1\pc$. (a) Comoving rates of the photo-meson interactions, of the energy losses by Bethe--Heitler pair production, synchrotron emission and IC scattering, of the diffusive escape and of the acceleration ($\eta_\mathrm{acc}=1$); the advection time equals the free escape time $R'/c$. Vertical lines mark $E'_\mathrm{max}=10^{17}$, $10^{18}\eV$ and the Hillas limit. (b) Primary plus cascade emission fitted to the data for free escape and for Kolmogorov and Bohm diffusion with advection ($E'_\mathrm{max}=10^{18}\eV$).}
\label{fig:confinement}
\end{figure}

So far the protons leave the emission region on the light-crossing time $R'/c$. The protons that produce the cascade, $E'\approx10^{17}$--$10^{18}\eV$, have Larmor radii $R'_L=E'/eB'\approx(0.01$--$0.1)R'$ and diffuse in the turbulent field of the emission region. We take $t'_\mathrm{diff}=R'/c+R'^2/2\kappa$ with $\kappa=cR'_L/3$ for Bohm diffusion, the strongest confinement, or $\kappa=(c/3)R'^{2/3}R'^{1/3}_L$ for Kolmogorov turbulence with coherence length $R'$. The diffusive term is the mean escape time in one dimension; for a sphere the escape time is 3--7.5 times shorter ($R'^2/6\kappa$ from the centre, $R'^2/15\kappa$ averaged over the volume), so that our results give an upper limit to the effect of confinement. Protons still inside the emission region after its dynamical time, $t'_\mathrm{adv}=r/(\beta\Gamma c)\simeq R'/c$, are advected with the jet; since $R'_L/R'$ does not change in a conical jet with $B'\propto1/r$, we count them as lost to adiabatic cooling. We solve \am\ with the energy-dependent proton sink $1/t'_\mathrm{diff}+1/t'_\mathrm{adv}$; the beam consists of the diffusing protons and of the neutrons from photo-meson production, which escape on $R'/c$ and decay into protons after $9\kpc\,(E/10^{18}\eV)$. Figure~\ref{fig:confinement}a compares these time scales with those of the interactions and losses: photo-meson interactions are more frequent than escape by Bohm diffusion at $E'\approx10^{17}$--$10^{18}\eV$, while all interactions and losses are slower than advection. The acceleration time, $t'_\mathrm{acc}=\eta_\mathrm{acc}\,R'_L/c$, equals $R'/c$ at $E'=E_H/\eta_\mathrm{acc}$, where $E_H=eB'R'$ is the Hillas energy (table~\ref{tab:fiducial}), so that $E'_\mathrm{max}=10^{17}$, $10^{18}\eV$ and the Hillas limit correspond to $\eta_\mathrm{acc}\approx100$, 10 and 1.

The beam then carries only 2--6\% (Kolmogorov) or 0.1--2.4\% (Bohm) of the injected proton energy, as the low-energy protons are advected. The protons near and above $E'_\mathrm{max}$, which produce the cascade, still diffuse out (the escape probability is 0.25--0.26 at $E_H$ in both cases), so that the required proton content increases only moderately (table~\ref{tab:confinement}): $f=0.08$--0.22 for Kolmogorov and 0.13--0.48 for Bohm diffusion, still below the SED limit, with an unchanged description of the data (figure~\ref{fig:confinement}b). Neutrons, which are neither confined nor deflected before they decay, make up 18--25\% (Kolmogorov) and 34--78\% (Bohm) of the cascade, compared with 3--6\% for free escape. A dynamical time of $3R'/c$ changes $f$ by less than 10\%. The in-source neutrino flux scales with $f$ and increases by a factor of 5--11 for Bohm diffusion; since the escaping protons are fixed by the VERITAS data, the ratio of the in-source neutrinos to the cascade measures the escape efficiency. The electron antineutrinos from the decay of the escaping neutrons~\cite{Yasuda2025}, with $5\times10^{-4}$ of the neutron energy, peak at 1--3\,PeV and amount to only $\sim10^{-3}$ of the in-source neutrino power.

\begin{table}[tbp]
\centering
\footnotesize
\setlength{\tabcolsep}{4pt}
\begin{tabular}{@{}lcccc@{}}
\toprule
Escape & Beam & $f$ & $P_p$ [$\ergs$] & Neutrons \\
\midrule
Free ($R'/c$) & 99--99.7\% & 0.046, 0.035, 0.025 & $1.2\times10^{44}$, $1.5\times10^{43}$, $6.1\times10^{42}$ & 3--6\% \\
Kolmogorov + advection & 2--6\% & 0.22, 0.13, 0.076 & $6.6\times10^{44}$, $5.9\times10^{43}$, $2.1\times10^{43}$ & 18--25\% \\
Bohm + advection & 0.1--2.4\% & 0.48, 0.25, 0.13 & $1.3\times10^{45}$, $1.1\times10^{44}$, $3.4\times10^{43}$ & 34--78\% \\
\bottomrule
\end{tabular}
\caption{Proton confinement: fraction of the injected proton energy carried by the beam, proton content relative to the SED limit of each case and proton power that reproduce the VERITAS data for $E'_\mathrm{max}=10^{17}$, $10^{18}\eV$ and the Hillas limit, and share of the cascade at 1\,TeV produced by neutrons. The free-escape values of $f$ and $P_p$ are those of table~\ref{tab:results} (protons only); the neutron share is computed with the neutrons included. The beam of the free-escape case includes the escaping neutrons and therefore exceeds the escaping fraction of the proton energy in table~\ref{tab:results}.}
\label{tab:confinement}
\end{table}

\section{Deflection of the protons near the source}\label{sec:environment}

The proton powers of section~\ref{sec:results} assume that the escaping protons keep the beaming pattern of the emission region (eq.~\eqref{eq:Q}) until they reach intergalactic space. Magnetic fields in and around the source can broaden the beam: if blazars are embedded in the magnetized structures of filaments or clusters of galaxies, the isotropization of the protons raises the required cosmic-ray luminosity by one to two orders of magnitude \cite{Murase2012,Takami2013}. Here we estimate how much scattering the scenario tolerates and which fields along the line of sight are compatible with it.

The deflected protons arrive over times much longer than the variability time of the emission region (see the fourth consequence below), so that the relevant pattern is that of the time-averaged emission, $dE/d\Omega\propto\delta^3(\theta)$ with $\delta(\theta)=[\Gamma(1-\beta\cos\theta)]^{-1}$; the observer, at $\theta_v=\arcsin(1/\Gamma)=3.8^\circ$ from the jet axis ($\delta=\Gamma$), lies off the core of the beam, where the flux is 8 times lower than on the axis. We convolve this pattern with a Gaussian kernel of rms width $\theta_s$ on the sphere (total rms angle, $\langle\theta^2\rangle=\theta_s^2$, i.e.\ $\theta_s/\sqrt2$ per axis) and denote by $\eta(\theta_s)$ the factor by which the proton power has to be raised to keep the flux towards the observer. Scattering by $\theta_s\lesssim5^\circ$ costs nothing ($\eta=0.8$--1), because it redirects protons from the brighter core of the beam towards the observer; for larger angles
\begin{equation}
\eta(\theta_s)\simeq\frac{1}{4}\,\Gamma^2\theta_s^2\quad(20^\circ\lesssim\theta_s\lesssim70^\circ),\qquad
\eta\to\Gamma^2\approx225\quad\text{(isotropic protons)},
\label{eq:eta}
\end{equation}
and the numerical convolution gives $\eta=4.3$, 14, 29 and 54 at $\theta_s=15^\circ$, $28^\circ$, $41^\circ$ and $56^\circ$. The isotropic value is halved if the protons of the counter-jet are isotropized as well. Since the VERITAS data require a fraction $f=0.025$--0.046 of the SED limit (table~\ref{tab:results}), the proton content stays below the limit for $\eta<1/f=22$--40, i.e.\ for $\theta_s\lesssim35^\circ$--$48^\circ$, whereas an isotropized beam would require 6--10 times the limit (3--5 if the protons of the counter-jet are isotropized as well). An IGMF of $\gtrsim10^{-14}\G$ raises the required $f$ (section~\ref{sec:discussion}), e.g.\ by a factor of 3 for $3\times10^{-14}\G$, and reduces the tolerable broadening accordingly, to $\eta<7$--13 or $\theta_s\lesssim20^\circ$--$27^\circ$. Diffusive confinement in the emission region (section~\ref{sec:confinement}) has a similar effect, $\eta<2$--8 for Bohm diffusion, but the neutrons, which then make up a large part of the cascade, are not deflected before they decay. (For the instantaneous $\delta^4$ pattern these angles are 15--19\% larger and the isotropic value is $\frac{3}{4}\Gamma^2$.) The scenario therefore fails only if the protons are nearly isotropized before they leave the environment of the source.

In a turbulent field of rms strength $B$ and coherence length $\lambda_c$, a proton with a Larmor radius $R_L=E/eB\simeq1.1\kpc\,(E/10^{18}\eV)(B/\mu\mathrm{G})^{-1}\gtrsim\lambda_c$ is deflected over a path $L\gg\lambda_c$ by \cite{HarariEtAl2002}
\begin{equation}
\theta_s\simeq\frac{(L\lambda_c/2)^{1/2}}{R_L}\simeq3.7^\circ\left(\frac{E}{10^{19}\eV}\right)^{-1}\frac{K}{\mu\mathrm{G\,kpc}},\qquad
K\equiv B\,(L\lambda_c)^{1/2},
\label{eq:thetas}
\end{equation}
valid for paths longer than the largest scale of the turbulence. A \crp\ simulation of protons of $2\times10^{18}$ and $2\times10^{19}\eV$ in Kolmogorov turbulence ($\lambda_c=0.3\kpc$, $L=2$--$100\kpc$) gives rms deflections 7--14\% smaller than eq.~\eqref{eq:thetas}; successive regions add in quadrature, and for $R_L\lesssim\lambda_c$ the protons are isotropized. The protons that produce the cascade have median energies of $2\times10^{18}$--$2\times10^{19}\eV$ (the lower value applies to $E'_\mathrm{max}=10^{17}\eV$ and the higher one to the Hillas limit). The beam is then unaffected ($\eta\leq1$) for $K\lesssim0.3$--$3\muG\kpc$, and the proton content remains below the SED limit ($\eta<1/f$) for $K\lesssim2$--$26\muG\kpc$. An IGMF of $10^{-13}\G$ has $K\simeq3\times10^{-3}\muG\kpc$ over the whole line of sight and plays no role here.

Fields that move with the flow do not broaden the beam. For $\delta=\Gamma$ the protons that reach the observer move at $90^\circ$ to the jet axis in the comoving frame, i.e.\ they leave the jet through its side; deflections in the field of the emission region, or of jet plasma moving with the same $\Gamma$, only redistribute the directions in the comoving frame, in which the protons are isotropic, and leave the pattern unchanged. A slower layer around the spine of the jet \cite{Ghisellini2005} still beams the protons into an angle $\sim1/\Gamma_\mathrm{sh}$: we estimate that isotropization in a layer with $\Gamma_\mathrm{sh}=5$, 3 and 2 raises the required proton power by factors of $\approx3$, 7 and 17, including the loss of about half of the proton energy in the laboratory frame. Outside the jet the relevant field is that of the ambient medium. The emission region of our model, with $R'=r/\Gamma$, corresponds to a half-opening angle $1/\Gamma=\theta_v$, the usual choice in SED models. The intrinsic opening angles measured for parsec-scale jets are smaller (median full opening angle $1.3^\circ$ \cite{Pushkarev2017}; the jet of 3C\,273 is collimated out to $\sim10^{7}$ Schwarzschild radii, $\approx300\pc$ \cite{Okino2022}). For a jet of this width the line of sight leaves the jet beyond a distance of order $r$ and runs at $\approx\theta_vs\approx0.07s$ from its axis after a path $s$; for a jet as wide as the modelled region it runs along the edge of the jet. On parsec scales the field of the ambient medium is not known. A static field $B_1(r/1\pc)^{-1}$ tangled on scales of $0.1r$ would give $\theta_s\approx16^\circ\,(B_1/\mathrm{mG})(E/2\times10^{18}\eV)^{-1}$ between 1\,pc and 1\,kpc, so that $\eta<1/f$ requires $B_1\lesssim2$ and 30\,mG for $2\times10^{18}$ and $2\times10^{19}\eV$, i.e.\ 1.4\% and 19\% of the comoving field of the jet at 1\,pc.

On kiloparsec scales the line of sight crosses the host galaxy, the radio lobes and the medium around them (table~\ref{tab:env}). The host has an early-type light profile with a disturbed morphology \cite{Martel2003}. Elliptical galaxies have no large-scale regular field, and their fluctuation-dynamo fields are estimated as 0.1--$1.3\muG$ for a uniform thermal electron density (1.4--$6.2\muG$ for a King profile), driven by turbulence on $\approx0.3\kpc$ and correlated on $\approx0.1\kpc$ \cite{Seta2021}. For $1\muG$ over 10\,kpc, $K\simeq1.0\muG\kpc$, which is negligible at $2\times10^{19}\eV$ and gives $\theta_s\approx19^\circ$ at $2\times10^{18}\eV$. The kiloparsec jet extends to $\approx23''$, i.e.\ $\approx60\kpc$ in projection. At the viewing angle of the parsec-scale jet, $\theta_v=3.8^\circ$, it would be $\approx0.9$\,Mpc long; larger angles are usually adopted for the kiloparsec jet ($15^\circ$ in Ref.~\cite{Tavecchio2025}), which implies a bend of $\gtrsim10^\circ$ between the two scales, and for a viewing angle $\leq20^\circ$ the length is $\gtrsim180\kpc$. Its magnetic field runs along the jet in its inner part and along its edges further out \cite{Perley2017}; the line of sight, which is set by the parsec-scale jet, lies $\gtrsim7\kpc\,(s/100\kpc)$ from the axis of a straight jet and further from that of a bent one. The jet is embedded in a diffuse radio halo of $\approx30''\times45''$ \cite{Perley2017}, i.e.\ $80\times120\kpc$ \cite{Punsly2016}, interpreted as the radio lobes of a source seen close to the jet axis \cite{Punsly2016} (see also Ref.~\cite{Perley2017}). The halo is projected onto the core, so that protons travelling towards the observer cross lobe plasma over a path comparable to the length of the jet. The lobes of powerful radio sources have fields of 0.3--1.3 times the equipartition value \cite{Croston2005,Ineson2017}; if the time-averaged jet power of 3C\,273, $(0.7$--$3.7)\times10^{44}\ergs$ \cite{Punsly2016}, is stored for $10^{7}$--$10^{8}$\,yr in the volume of the halo (with a depth of 400\,kpc), the equipartition field is $\approx2$--$13\muG$. The lobes of 3C\,273 are weak, with a time-averaged power two to three orders of magnitude below that of the core jet (section~\ref{sec:fiducial}); for the lowest power, an age of $10^{7}$\,yr and a field of 0.4 times the equipartition value, the median of Ref.~\cite{Ineson2017}, the lobe field is $\approx0.7\muG$. A tangled lobe field of $1\muG$ with $\lambda_c=3\kpc$ over 200\,kpc has $K\simeq24\muG\kpc$: it isotropizes protons of $2\times10^{18}\eV$ and deflects those of $2\times10^{19}\eV$ by $\approx46^\circ$. The polarization of the halo is low, below 5\% in its north-western part and up to 10--15\% elsewhere \cite{Perley2017}, and gives no evidence for a field ordered on the scale of the halo. Beyond the lobes, cluster fields of $\sim1\muG$ with coherence lengths of 5--30\,kpc \cite{CarilliTaylor2002} would isotropize the beam, whereas a group field of $0.1\muG$ has $K\simeq5.5\muG\kpc$.

\begin{table}[tbp]
\centering
\small
\begin{tabular}{@{}lcccccc@{}}
\toprule
Region & $B$ & $L$ & $\lambda_c$ & $K$ & \multicolumn{2}{c}{$\theta_s$ ($\eta$) for a proton energy of} \\
 & [$\mu$G] & [kpc] & [kpc] & [$\mu$G\,kpc] & $2\times10^{18}\eV$ & $2\times10^{19}\eV$ \\
\midrule
Host galaxy & 1 & 10 & 0.1 & 1.0 & $19^\circ$ (6.7) & $2^\circ$ (0.8) \\
Lobes & 0.3 & 200 & 3 & 7.3 & iso. & $14^\circ$ (3.8) \\
Lobes & 1 & 200 & 3 & 24 & iso. & $46^\circ$ (37) \\
Lobes & 3 & 200 & 3 & 73 & iso. & iso. \\
Group & 0.1 & 300 & 10 & 5.5 & iso. & $10^\circ$ (2.2) \\
Cluster & 1 & 300 & 10 & 55 & iso. & iso. \\
\bottomrule
\end{tabular}
\caption{Illustrative deflections of the protons in the environment of 3C\,273 (eq.~\eqref{eq:thetas}) and, in parentheses, the factor $\eta$ by which the required proton power increases; ``iso.'' marks $\theta_s>90^\circ$, i.e.\ isotropized protons ($\eta\approx225$). The field strengths and coherence lengths are assumptions discussed in the text; successive regions add in quadrature in $K$.}
\label{tab:env}
\end{table}

These estimates have four consequences. First, fields that are shaped by the jet do not affect the beam: this holds for the fields advected with the flow and for a field stretched along the jet axis, in which the protons keep their pitch angle $\approx\theta_v$ and the axisymmetric pattern is preserved. Nor do the host galaxy and a weakly magnetized group isotropize the beam 
if the cascade is produced by protons of $\approx2\times10^{19}\eV$: together with a $0.3\muG$ lobe they give $K\simeq9\muG\kpc$, $\theta_s\approx17^\circ$ and $\eta\approx5$. For $E'_\mathrm{max}=10^{17}\eV$ the same fields isotropize the $2\times10^{18}\eV$ protons, and the required proton power would exceed the SED limit by a factor of $\approx10$ (5 if the protons of the counter-jet are isotropized as well). A line-of-sight origin therefore favours $E'_\mathrm{max}$ close to the Hillas limit. Second, the decisive unknown is the tangled field of the lobes, which must satisfy $K\lesssim26\muG\kpc$, e.g.\ $B\lesssim1\muG$ for $\lambda_c=3\kpc$ and $L=200\kpc$ ($0.75\muG$ for the 400\,kpc depth assumed for the halo); this is at the lower end of our estimate and comparable to the $\approx0.7\muG$ obtained for the weakest lobes. Third, neutrons produced in photo-meson interactions are not deflected \cite{AtoyanDermer2003}; their decay length, $9\kpc\,(E/10^{18}\eV)$, carries them beyond the nucleus and the host galaxy, and at $2\times10^{19}\eV$ through most of the lobe, but at $r=1\pc$ they are at most a fraction $1-f_\mathrm{esc}\lesssim0.2$ of the protons. Fourth, scattering by $\theta_s$ over a path $L$ delays the protons by $\Delta t\simeq L\theta_s^2/4c\approx1\times10^{4}\,\mathrm{yr}\,(L/100\kpc)(\theta_s/20^\circ)^2$ for an observer far beyond the scattering region (three times the value for scattering along the whole path \cite{WaxmanMiraldaEscude1996}; see also Ref.~\cite{Kalashev2025GRB}). Even a scattering by $\theta_s\approx1^\circ$, too weak to change the flux, therefore smooths the proton output over $\approx25\,\mathrm{yr}\,(L/100\kpc)$ or longer, so that the cascade can be steady even for an IGMF too weak to smooth it (see section~\ref{sec:discussion}), and the proton power of section~\ref{sec:results} is an average over this time. Conversely, a cascade that varies within a time $t_\mathrm{var}$ requires $\theta_s\lesssim0.35^\circ\,(t_\mathrm{var}/3\,\mathrm{yr})^{1/2}(L/100\kpc)^{-1/2}$, which none of the tangled fields of table~\ref{tab:env} satisfies (the host galaxy alone delays protons of $2\times10^{19}\eV$ by $\approx9$\,yr). A tangled lobe field of $0.7\muG$, the weakest estimated above, delays protons of $2\times10^{19}\eV$ by $\approx5\times10^{4}$\,yr; year-scale variability would require a lobe field $\lesssim5$\,nG, a field ordered along the line of sight, which does not disperse the arrival times, or a cascade dominated by neutrons, as for strong confinement (section~\ref{sec:confinement}).

\section{Discussion}\label{sec:discussion}

Our one-dimensional calculation gives the maximum point-like cascade flux. A photon of energy $E_\gamma$ is produced by IC scattering of the CMB by pairs of energy $E_e$, which are deflected by $\theta_d$ before they cool,
\begin{equation}
E_e\simeq m_ec^2\left(\frac{3E_\gamma}{4\epsilon_\mathrm{CMB}}\right)^{1/2},\qquad \theta_d\simeq\frac{\lambda_\mathrm{IC}}{R_L},
\end{equation}
where $\epsilon_\mathrm{CMB}$ is the mean CMB photon energy, $\lambda_\mathrm{IC}$ the IC cooling length and $R_L$ the Larmor radius ($\lambda_\mathrm{IC}\simeq40$ and 12\,kpc at 0.3 and 3\,TeV, much shorter than the coherence length of the IGMF). In a proton-induced cascade the VHE photons are produced all along the line of sight, with median comoving distances from Earth of 380, 290 and 200\,Mpc at 0.3, 1 and 3\,TeV, and a photon produced at a distance $x$ appears at an angle $\theta\simeq\theta_d\,(D_c-x)/D_c$ and is delayed by $\Delta t\simeq x(D_c-x)\,\theta_d^2/(2cD_c)$.

To quantify these effects, we repeated step (ii) of section~\ref{sec:propagation} in three dimensions. The protons that produce the cascade, with median energies of $2\times10^{18}$--$2\times10^{19}\eV$ (section~\ref{sec:environment}), are deflected by less than $0.1^\circ$ for $B\lesssim10^{-13}\G$, so that their secondaries can be injected radially at a distance $D_c-x_j$ from the source, in random directions, and collected on a sphere of radius $D_c$ around it. This is equivalent to an isotropic proton emission, which is adequate for the flux within $\sim1^\circ$ because the proton beam is broader (opening angle $\approx1/\Gamma\approx4^\circ$). The apparent offset $\theta$ is the angle between the arrival direction and the direction to the source, and the delay is the excess of the path length over $D_c$. The IGMF is Kolmogorov turbulence with a coherence length of 1.07\,Mpc (wavelengths 0.08--5\,Mpc) and $B(z)=B_0(1+z)^2$ (below we write $B$ for $B_0$); unlike the one-dimensional Green's functions of section~\ref{sec:propagation}, which follow the cascade down to 10\,GeV, only photons above 100\,GeV and pairs above 1\,TeV are followed. 
Without a field, the simulation reproduces the one-dimensional flux within 6\% (10\% for $E'_\mathrm{max}=10^{17}\eV$) at 0.1--7\,TeV. The simulated angles are 1.7--2.6 times smaller than the estimate above, as expected because the deflection accumulated while the pairs cool is $\approx\lambda_\mathrm{IC}/2R_L$ and because only the field component perpendicular to the pair momentum deflects them.

\begin{figure}[tbp]
\centering
\includegraphics[width=\textwidth]{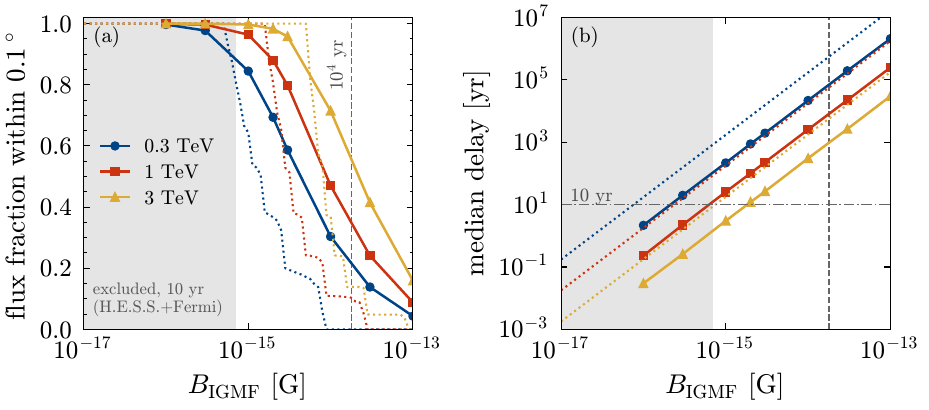}
\caption{(a) Fraction of the cascade flux within $0.1^\circ$ of 3C\,273 and (b) median delay of the cascade photons at 0.3, 1 and 3\,TeV as functions of the IGMF strength (Kolmogorov turbulence with a coherence length of 1.07\,Mpc, $E'_\mathrm{max}=10^{18}\eV$). Markers: three-dimensional \crp\ simulations; dotted lines: the estimate $\theta_d\simeq\lambda_\mathrm{IC}/R_L$ applied to the production points of the one-dimensional cascade. The shaded region is excluded by the absence of GeV halos for blazar activity times of 10\,yr \cite{HESSFermiIGMF2023}, and the dashed line is the corresponding limit for $10^4$\,yr. The dash-dotted line in (b) marks a delay of 10\,yr.}
\label{fig:igmf}
\end{figure}

Half of the cascade flux falls within $0.1^\circ$, the angular resolution of VERITAS \cite{VERITASPerf2015}, for $B\lesssim4\times10^{-15}$, $9\times10^{-15}$ and $2\times10^{-14}\G$ at 0.3, 1 and 3\,TeV (figure~\ref{fig:igmf}a and table~\ref{tab:igmf}); for the $0.08^\circ$ resolution of CTAO at 0.3\,TeV \cite{CTAOprod5IRF2021} the bound is $3\times10^{-15}\G$. In stronger fields the cascade forms a halo ($\theta_{68}=0.5^\circ$ at 0.3\,TeV for $10^{-14}\G$), and the point-like fraction increases with energy. Because the SED limit exceeds the required proton content by a factor $\gtrsim20$, the point-like part can still reproduce the VERITAS spectrum. Fitting only the flux within $0.1^\circ$ above 100\,GeV (below, we conservatively keep the full flux) leaves the required proton power unchanged within 5\% for $B\leq10^{-15}\G$ and increases it by factors of 1.2, 1.7--1.9, 3.2--3.3 and 7.2--7.6 for $3\times10^{-15}$, $10^{-14}$, $3\times10^{-14}$ and $10^{-13}\G$ (table~\ref{tab:igmf}), at most 35\% of the limit.

The median delay is 220, 25 and $3\,\mathrm{yr}\,(B/10^{-15}\G)^2$ at 0.3, 1 and 3\,TeV (figure~\ref{fig:igmf}b; \textit{cf.}\ Ref.~\cite{Kalashev2025GRB}). The delays are broadly distributed, with the 16th and 84th percentiles at 0.05 and 10 times the median at each energy, so that a change of the proton output is followed promptly but only in part: after a step-like change, the fraction of the photon flux above 350\,GeV that has followed within three years is 75\%, 56\%, 33\% and 19\% for $B=10^{-16}$, $2\times10^{-16}$, $5\times10^{-16}$ and $10^{-15}\G$. The response is faster at higher energies, as found for femtogauss fields in Ref.~\cite{Prosekin2012}. The lower limits on the IGMF from the absence of cascade emission depend on the assumed activity time of the blazars \cite{Dermer:2010mm}. Our cascade spectra assume a steady proton output, i.e.\ an activity time longer than these delays. The current active phase of the jet of 3C\,273 has been estimated to have lasted $\lesssim10^5$\,yr \cite{Stawarz2004}; an activity time of $10^5$\,yr suffices for $B\lesssim2\times10^{-14}\G$ even at 0.3\,TeV, whereas for shorter activity times only the part of the cascade with shorter delays, which is the more point-like part, has arrived. The same condition applies to the delay of the protons in the environment of the source (section~\ref{sec:environment}), which reaches $(0.6$--$1.1)\times10^{5}$\,yr for the largest tolerable deflections, $\theta_s=35^\circ$--$48^\circ$ over 200\,kpc. A cascade that is point-like at 0.3\,TeV requires $B\lesssim4\times10^{-15}\G$ along the line of sight; for $B\gtrsim6\times10^{-16}\G$ more than half of the flux at 1\,TeV is delayed by more than a decade, so that the cascade is largely steady, as the seasonal VERITAS light curve suggests \cite{Benbow2025}. This window is compatible with the lower limits from the absence of GeV halos around TeV blazars for activity times of 10\,yr, $B>3\times10^{-16}\G$ \cite{FermiIGMF2018} (see also Ref.~\cite{NeronovVovk2010}) and $B>7\times10^{-16}\G$ \cite{HESSFermiIGMF2023}. 
For the limits for activity times $\geq10^4$\,yr, $B>1.8\times10^{-14}\G$ \cite{HESSFermiIGMF2023}, most of the cascade at 0.3--1\,TeV is extended, but its point-like part reproduces the VERITAS data with 2.5 times more protons. If the protons are in addition confined by diffusion in the emission region (section~\ref{sec:confinement}), the required proton content for this field is 17--44\% (Kolmogorov) or 27--66\% (Bohm) of the SED limit. Spectral fits of proton-induced cascades from TeV blazars give $10^{-17}<B<3\times10^{-14}\G$ \cite{EsseyAndoKusenko2011}.
The lower limits from GeV halos do not refer to the line of sight to 3C\,273. They are combined
limits from several hard-spectrum BL~Lac objects, obtained under the assumption of a single field strength for all of their lines of sight \cite{FermiIGMF2018,HESSFermiIGMF2023}. (In
Ref.~\cite{HESSFermiIGMF2023}, the results come mainly from 1ES\,0229+200 and 1ES\,1101$-$232.) These results do not require such a field everywhere: for 1ES\,0229+200 they translate into fields above
$10^{-16}$--$10^{-15}\G$ in at least 60\% of space, because the cascade that develops outside
the magnetized regions is not deflected \cite{Dolag2011}. A substantial part of any line of
sight, and a larger part of some, can therefore lie in much weaker fields.

The protons must also produce the observed secondary gamma rays before crossing any strongly magnetized structure. A straight line meets a galaxy or a cluster of galaxies after a mean
path $L_{\min}\sim1/(\pi R^2n)\sim(1$--$5)\times10^{3}\Mpc$~\cite{Aharonian2013}. 
The probability that a line of sight of length $D$ meets no such obstruction is
$\exp(-D/L_{\min})$: $\lesssim0.5$ for a source at $z\approx1$, and $\approx0.5$--0.9 for
3C\,273 ($D_c=652\Mpc$). Because an obstruction removes only the part of the cascade produced between the obstruction and Earth, the point-like flux of 3C\,273 may be reduced but remain observable. Filaments fill $\approx6\%$ of the
volume \cite{Cautun2014}, so that the line of sight crosses of order ten of them, and what
matters is their field: the cascade that the protons produce after crossing a filament
300\,Mpc from Earth stays within $0.1^\circ$ of the source if $K\lesssim0.1\muG\kpc$ for
protons of $2\times10^{19}\eV$ (eq.~\eqref{eq:thetas}), e.g.\ $B\lesssim0.2$\,nG over 2\,Mpc
with $\lambda_c=100\kpc$.
The field inside filaments is uncertain, and two cases must be distinguished. If it is only the
void field, $\lesssim4\times10^{-15}\G$, amplified by the compression of the gas
($B\propto\rho^{2/3}$, for overdensities up to $\sim100$), it stays below $10^{-13}\G$, three
orders of magnitude below the 0.2\,nG at which a filament deflects the protons significantly. If instead filaments carry the tens of nG inferred from stacked
synchrotron emission and rotation measures \cite{Vernstrom2021,Carretti2022}, protons of
$2\times10^{19}\eV$ are deflected by tens of degrees in a single crossing (eq.~\eqref{eq:thetas}; see also Ref.~\cite{Murase2012}),
and the cascade they produce beyond the filament is lost from the point source. 
Which of the two applies along a
given line of sight is not known, but there is a strong selection effect: a point-like
secondary component can be observed only from sources whose lines of sight avoid magnetized
structures and cross weak fields, so that the sources in which it is detected are, by
selection, seen through fields below the average, and limits derived from other blazars need
not apply to them. If the VHE emission of 3C\,273 is secondary, its line of sight is likely to cross magnetic fields that are below average.

\begin{table}[tbp]
\centering
\small
\begin{tabular}{@{}ccccccc@{}}
\toprule
$B$ & \multicolumn{3}{c}{Flux fraction within $0.1^\circ$} & $\theta_{68}$ (1\,TeV) & $\Delta t$ (1\,TeV) & $P_p/P_p^\mathrm{1D}$ \\
\cmidrule(lr){2-4}
[G] & 0.3\,TeV & 1\,TeV & 3\,TeV & [deg] & [yr] & \\
\midrule
$10^{-16}$ & 1.00 & 1.00 & 1.00 & 0.002 & 0.23 & 1.00 \\
$3\times10^{-16}$ & 0.98 & 1.00 & 1.00 & 0.006 & 2.2 & 1.00 \\
$10^{-15}$ & 0.84 & 0.96 & 1.00 & 0.021 & 26 & 1.00--1.05 \\
$3\times10^{-15}$ & 0.59 & 0.80 & 0.96 & 0.062 & 230 & 1.2 \\
$10^{-14}$ & 0.30 & 0.47 & 0.71 & 0.22 & $2.6\times10^3$ & 1.7--1.9 \\
$3\times10^{-14}$ & 0.14 & 0.24 & 0.42 & 0.61 & $2.3\times10^4$ & 3.2--3.3 \\
$10^{-13}$ & 0.04 & 0.09 & 0.16 & 2.1 & $2.5\times10^5$ & 7.2--7.6 \\
\bottomrule
\end{tabular}
\caption{Three-dimensional cascade in a turbulent IGMF (coherence length 1.07\,Mpc): fraction of the flux within $0.1^\circ$, 68\% containment angle and median delay at 1\,TeV for $E'_\mathrm{max}=10^{18}\eV$, and the proton power required when only the flux within $0.1^\circ$ is fitted to the VERITAS data, relative to the one-dimensional result (range over the three values of $E'_\mathrm{max}$).}
\label{tab:igmf}
\end{table}

The allowed proton content (the SED limit), and hence the maximum cascade, depends on the comoving dust field, which close to $R_\mathrm{dust}$ is sensitive to the geometry of the dust emission and to its uncertain radius and luminosity (table~\ref{tab:sens}). At $r=1\pc$, a thin dust ring (eq.~\eqref{eq:ring}), a dust radius at the upper end of its uncertainty ($0.673\pc$) or the highest dust luminosity change $u'_\mathrm{dust}$ by factors of 0.75--3.8 and the SED limit by factors of 0.24--1.7 (0.35--1.2 for $E'_\mathrm{max}=10^{18}\eV$), but the proton power required by the VERITAS data changes by at most 12\%, because it is set by the propagation; it remains 2--20\% of the limit. At $r=0.6\pc$ ($1.06R_\mathrm{dust}$) the prescription matters. With the interpolated field, $u'_\mathrm{dust}=1.3\ergcc$, the photo-hadronic losses in the source are an order of magnitude larger than at 1\,pc (4--17\% of the proton energy), the SED restricts the proton power to $P_p<4.0\times10^{44}$, $1.6\times10^{44}$ and $9.8\times10^{43}\ergs$ for $E'_\mathrm{max}=10^{17}$, $10^{18}$ and $10^{19}\eV$, and the VERITAS data require 76\%, 29\% and 17\% of this limit (the in-source neutrinos then give at most 8\% of the events of the IceCube upper limit). For a thin ring the dust photon field at 0.6\,pc is 23 times weaker, the solution is closer to that at 1\,pc ($B'=0.39\G$, $P_B/P_e\approx3$), and 7--19\% of the limit suffice. A line-of-sight origin of the VHE emission therefore favours a dilute comoving dust field: for $u'_\mathrm{dust}$ up to $0.06\ergcc$ at most 20\% of the limit is needed, whereas for $1.3\ergcc$ 17--76\% of the limit is needed, 2.5--4 times more than for the thin ring with the same $E'_\mathrm{max}$. This places the dissipation zone beyond the hot-dust radius, or at it if the dust emission is concentrated in a thin ring.

\begin{table}[tbp]
\centering
\footnotesize
\setlength{\tabcolsep}{4pt}
\begin{tabular}{@{}lcccccc@{}}
\toprule
Dust field & $r$ & $u'_\mathrm{dust}$ & $B'$ & $P_\mathrm{jet}$ & $P_p$ limit & $P_p$ for VERITAS \\
 & [pc] & [$\ergcc$] & [G] & [$\ergs$] & [$\ergs$] & [$\ergs$] \\
\midrule
Interpolated (fiducial) & 1 & $8.8\times10^{-3}$ & 0.16 & $3.7\times10^{46}$ & $4.2\times10^{44}$ & $1.2\times10^{44}$, $1.5\times10^{43}$, $6.1\times10^{42}$ \\
Thin ring & 1 & $6.6\times10^{-3}$ & 0.13 & $4.4\times10^{46}$ & $5.2\times10^{44}$ & $1.3\times10^{44}$, $1.4\times10^{43}$, $6.1\times10^{42}$ \\
$R_\mathrm{dust}=0.673\pc$ & 1 & $3.3\times10^{-2}$ & 0.30 & $1.7\times10^{46}$ & $1.5\times10^{44}$ & $1.3\times10^{44}$, $1.6\times10^{43}$, $5.6\times10^{42}$ \\
$L_\mathrm{dust}=1.2\times10^{46}$ & 1 & $1.3\times10^{-2}$ & 0.19 & $2.6\times10^{46}$ & $3.0\times10^{44}$ & $1.2\times10^{44}$, $1.5\times10^{43}$, $5.8\times10^{42}$ \\
\midrule
Interpolated & 0.6 & 1.3 & 1.8 & $5.1\times10^{46}$ & $1.6\times10^{44}$ & $3.0\times10^{44}$, $4.7\times10^{43}$, $1.6\times10^{43}$ \\
Thin ring & 0.6 & $5.6\times10^{-2}$ & 0.39 & $6.8\times10^{46}$ & $1.6\times10^{44}$ & $1.3\times10^{44}$, $1.6\times10^{43}$, $6.5\times10^{42}$ \\
\bottomrule
\end{tabular}
\caption{Sensitivity to the dust field ($L_\mathrm{dust}$ in $\ergs$). The 1\,pc solutions have $\gamma_\mathrm{min}=30$, those at 0.6\,pc the best-fitting $\gamma_\mathrm{min}$. The limit is given for $E'_\mathrm{max}=10^{18}\eV$ (set by the SED); the proton powers reproducing VERITAS are for $E'_\mathrm{max}=10^{17}$, $10^{18}\eV$ and the Hillas limit (1\,pc) or $10^{19}\eV$ (0.6\,pc). For the interpolated field at 0.6\,pc the limits for $E'_\mathrm{max}=10^{17}$ and $10^{19}\eV$ are $4.0\times10^{44}$ and $9.8\times10^{43}\ergs$.}
\label{tab:sens}
\end{table}

In our scenario the protons carry only $2\times10^{-4}$--$3\times10^{-3}$ of the jet power (up to $3.5\times10^{-2}$ if they are confined by Bohm diffusion, section~\ref{sec:confinement}), whereas proton-synchrotron models of the MeV--GeV hump \cite{Bottcher2013,Petropoulou2015} require $P_p\gtrsim10^{49}\ergs$; in our framework such solutions exist only for $r\geq2\pc$, with $P_p\gtrsim10^{50}\ergs$.
The alternative interpretations place the VHE emission in the extended jet, either as IC/CMB with $\delta=12$ \cite{Benbow2025}, a Doppler factor above the limits derived for the kpc knots from the \textit{Fermi} upper limits under equipartition, $\delta<9$ ($\delta<5$ without strong deceleration between knots A and D1) \cite{Meyer2014}, and from their proper motions, $\delta\lesssim5.5$--7.6 if the knots move with the flow \cite{Meyer2016}, or as IC scattering of the knot synchrotron photons by shear-accelerated electrons in a jet with $\Gamma\approx2$ \cite{Tavecchio2025}. The knots of the kpc jet, 12--22$''$ from the core, cannot be resolved from the core by Cherenkov telescopes, and the cascade is point-like for $B\lesssim4\times10^{-15}\G$ (figure~\ref{fig:igmf}); the two differ in their spectra and variability. Emission produced at the source, including the kpc jet, is suppressed by EBL absorption above a few TeV ($\tau=2.8$ at 3\,TeV and 6.5 at 10\,TeV), whereas the cascade, regenerated along the line of sight, extends to $\sim10\TeV$ with $E^2dN/dE\propto E^{\approx-0.4}$ and steepens above $\approx10\TeV$ ($E^2dN/dE\propto E^{\approx-1.8}$ between 10 and 20\,TeV). The seasonal VERITAS light curve is consistent with a constant flux \cite{Benbow2025}; year-scale variability sets the size of the emission region in the jet models ($R\approx10^{19}\cm$ in Ref.~\cite{Benbow2025}; a decay over $\sim3$\,yr in Ref.~\cite{Tavecchio2025}). Such variability is not expected for the lobe fields estimated in section~\ref{sec:environment}, which delay the protons by $\gtrsim10^{3}$\,yr, but it would not exclude the cascade if the protons cross the environment of the source undelayed: if a decline over $\approx3$\,yr is confirmed, a decline by 30\% (one half) requires $B\lesssim6\times10^{-16}\G$ ($2.5\times10^{-16}\G$), at or below the lower limits from GeV halos for activity times of 10\,yr \cite{FermiIGMF2018,HESSFermiIGMF2023},
which assume that the TeV emission of these blazars is primary, but within the range obtained if it is secondary \cite{EsseyAndoKusenko2011}; the photon index then increases as the flux declines, by $\approx0.5$ between 0.4 and 3\,TeV after three years for $5\times10^{-16}\G$. A decline of the whole flux within a few years, or one at the same rate at 0.3 and 3\,TeV, would disfavour the cascade. The predicted flux at 3--10\,TeV, $(4$--$7)\times10^{-14}\flux$, is a factor 2.3--7 below the 50-h differential sensitivity of CTAO-North (figure~\ref{fig:main}) \cite{CTAOprod5IRF2021}, so that measuring the spectral shape at these energies requires exposures of several hundred hours or longer \cite{CTAScience2019}.

Our results rest on several simplifications. The one-zone model and the non-simultaneous SED do not capture variability. For a viewing angle of $6^\circ$ ($\delta\simeq8.7$) the SED is equally well described but the jet power increases by a factor of $\approx7$ at $r=1\pc$, and the isotropic treatment of the external photons then overestimates the external-Compton emission by a factor of $\sim2.6$ \cite{DermerSchlickeiser1993,Dermer1995}. We neglected proton losses outside the emission region, which are small at 1\,pc, and heavier nuclei, which would be photodisintegrated at lower energies~\cite{Yasuda2025,KusenkoVoloshin2012}. The proton powers are for an $E^{-2}$ spectrum above 1.2\,GeV, whereas the cascade fixes only the protons above $\sim10^{18}\eV$; for an index of 2.2 with the same number of protons at $E'_\mathrm{max}$ the proton power would be 10--20 times higher. 
We assumed a homogeneous IGMF and a line of sight free of magnetized structures (see above). The line of sight to 3C\,273 passes  
$\approx3$\,Mpc in projection from M\,87, the centre of the Virgo cluster at 16.5\,Mpc, but only 3--8\% of the cascade photons at 0.3--3\,TeV are produced within 20\,Mpc of Earth, so that this region cannot change the flux by more than that. The VERITAS results are preliminary.

\section{Conclusions}\label{sec:conclusions}

We have modelled the long-term-average emission of the parsec-scale jet of 3C\,273 with \am, using external photon fields fixed by the GRAVITY sizes of the BLR and the hot-dust ring. Emission from inside the BLR is excluded by $\gamma\gamma$ absorption, and the SED is best described near the dust radius, $r\simeq0.6$--$1\pc$. At $r=1\pc$ the target photon field is dilute, so that the core SED allows a large proton content and nearly all protons escape the emission region.
Propagating these protons to Earth with \crp, we find that their line-of-sight cascade reproduces the VHE component reported by VERITAS for a proton power of $6\times10^{42}$--$1.2\times10^{44}\ergs$, without degrading the description of the LAT spectrum. If the protons are confined by diffusion in the emission region, the required proton power increases by a factor of up to 11, still below the SED limit, and neutrons produce a large part of the cascade. For comoving dust fields up to $0.06\ergcc$ this proton power hardly depends on the geometry and luminosity of the dust emission, and the allowed proton content exceeds it by a factor $\gtrsim5$; for the $1.3\ergcc$ of the interpolated field at 0.6\,pc the required power is 2.5--3 times higher and the allowed content exceeds it only by 1.3--6; a line-of-sight origin therefore favours a dilute dust field, i.e.\ a dissipation zone beyond the hot-dust radius unless the dust emission is ring-like. Three-dimensional simulations of the cascade show that it is point-like at 0.3\,TeV and largely steady up to 1\,TeV for an IGMF of $6\times10^{-16}$--$4\times10^{-15}\G$ along the line of sight, compatible with the lower limits from GeV halos for short blazar activity times; for weaker fields it follows changes of the proton output within a few years, first at the highest energies, but only if the protons cross the environment of the source undelayed, which the lobe fields estimated here make unlikely; a confirmed decline of the VHE flux would then also bound the IGMF from above. For the stronger fields implied by long activity times most of the cascade is extended, but its point-like part still reproduces the VERITAS data with a few times more protons. The interpretation requires that the proton beam is not isotropized before it leaves the environment of the source (rms deflection $\lesssim35^\circ$--$48^\circ$). This tolerance holds for free escape and a weak IGMF: diffusive confinement in the emission region or an IGMF of $\gtrsim10^{-14}\G$ raises the required proton power and lowers the tolerable broadening to $\eta<2$--13 (section~\ref{sec:environment}), so that the margins cannot all be used at once. Fields advected with or aligned with the jet, the host galaxy and a weakly magnetized group satisfy this condition for protons of $\approx2\times10^{19}\eV$, i.e.\ for $E'_\mathrm{max}$ close to the Hillas limit, provided that the tangled field of the radio lobes is $\lesssim0.7$--$1\muG$; for $E'_\mathrm{max}=10^{17}\eV$ the beam is likely to be isotropized (section~\ref{sec:environment}). The interpretation also requires that the line of sight crosses no strongly magnetized structure 
(section~\ref{sec:discussion}). The scenario predicts neutrino fluxes a factor $\gtrsim5$ below the reach of IceCube-Gen2 (1.7--2.4 for Bohm diffusion) and a point-like VHE source whose spectrum extends to $\sim10\TeV$, beyond the EBL horizon of the primary photons, which can be tested with deep observations by CTAO. 

\acknowledgments
This work made use of the \am\ and \crp\ codes and of data from the \textit{Fermi}-LAT, \textit{Swift}/BAT, INTEGRAL, \textit{Planck} and the ISDC 3C\,273 database. This research has made use of the CTA instrument response functions provided by the CTA Observatory and Consortium, see \url{https://www.cta-observatory.org/science/cta-performance/} (version prod5 v0.1; \url{https://doi.org/10.5281/zenodo.5499840}) for more details.
K.Y. was supported by the LANL-SoCal Hub Graduate Fellowship program and the UC SoCal Hub. S.R. was partially supported by a grant from the National Research Foundation (NRF, South Africa) through the National Institute for Theoretical and Computational Sciences (NITheCS). Y.I. is supported by JST FOREST Program (Grant Number JPMJFR256L, Japan), MEXT SPReAD Japan Grant Number JPMXP1726291302, and JSPS KAKENHI grant Nos. JP22K18277, JP26H00604, and JP26K22331. A.K.\ was supported by the U.S.\ Department of Energy (DOE) under Grant No.\ DE-SC0009937 and by the World Premier International Research Center Initiative (WPI), MEXT, Japan (Kavli IPMU).

During the preparation of this manuscript, the authors used Claude Fable 5.2 (Anthropic) to check the manuscript and the calculations. The authors reviewed and validated all AI-assisted output and take full responsibility for the content of this article.

\bibliographystyle{JHEP}
\bibliography{references}

\end{document}